\documentclass[11pt, reqno]{article}
\pdfoutput=1

\usepackage{jheppub}
\usepackage[utf8]{inputenc}
\usepackage[T1]{fontenc}
\usepackage{amsmath,amssymb,mathtools}
\usepackage{amsthm}
\usepackage{graphicx}
\usepackage[usenames,dvipsnames]{xcolor}
\usepackage{tikz}
\usetikzlibrary{shapes.geometric,arrows}
\usepackage{forest}
\usepackage{booktabs}
\usepackage{caption}
\usepackage{subcaption}
\usepackage{enumitem}
\usepackage{float}
\usepackage{listings}
\usepackage{underscore}
\usepackage{hyperref}
\hypersetup{colorlinks, urlcolor=Maroon, linkcolor=Maroon, citecolor=Maroon}

\newtheorem{thm}{Theorem}[section]
\newtheorem{prop}[thm]{Proposition}

\theoremstyle{definition}
\newtheorem{defn}[thm]{Definition}

\theoremstyle{remark}

\newcommand{\per}{\pi}
\newcommand{\be}{\begin{equation}}
\newcommand{\ee}{\end{equation}}
\newcommand{\nn}{\nonumber}
\newcommand{\id}{{\rm id}}
\newcommand{\pt}{{\rm PT}}
\newcommand{\SL}{{\rm SL}}
\newcommand{\ppn}{{\bf pp}}
\newcommand{\cN}{{\cal N}}
\newcommand{\cT}{{\cal T}}
\newcommand{\SDT}{{\rm SDT}}
\newcommand{\zt}{\zeta_2}
\newcommand{\zth}{\zeta_3}
\newcommand{\zf}{\zeta_4}
\newcommand{\zfi}{\zeta_5}
\newcommand{\inc}{\oplus}
\newcommand{\dec}{\ominus}

\tikzset{sigmapath/.style={thick, NavyBlue}}
\forestset{sdt/.style={for tree={font=\small, inner sep=1.5pt, l sep=5mm, s sep=2.5mm,
      edge={black!70}}},
  simple/.style={draw=Maroon, fill=Maroon!12, rounded corners=2pt, inner sep=2.5pt},
  mono/.style={draw=NavyBlue, fill=NavyBlue!8, circle, inner sep=0.8pt}}

\definecolor{wlkeyword}{RGB}{0,86,163}
\definecolor{wlcomment}{RGB}{120,120,120}
\lstdefinelanguage{Mathematica}{
  morekeywords={Module,Series,InverseSeries,SeriesCoefficient,Sum,Table,Coefficient,
    Expand,Normal,Factorial},
  sensitive=true, morecomment=[s]{(*}{*)}}
\title{Substitution Decomposition Trees, Z-Integrals, and the Planar Packing Problem}

\author[a]{Freddy Cachazo,}
\author[b]{Matteus Froese,}
\author[c,d]{Bruno Gim\'enez Umbert,}
\author[b]{and Rowan Yeats}
\affiliation[a]{Perimeter Institute for Theoretical Physics, Waterloo, ON N2L 2Y5, Canada}
\affiliation[b]{Department of Combinatorics \& Optimization, University of Waterloo, Waterloo, ON N2L 3G1, Canada}
\affiliation[c]{Department of Physics \& Astronomy, University of Waterloo, Waterloo, ON N2L 3G1, Canada}
\affiliation[d]{School of Physics \& Astronomy and Mathematical Sciences, University of Southampton, Southampton, SO17 1BJ, UK}

\abstract{
The substitution decomposition of permutations, as studied by Albert and Atkinson,
represents any permutation as a tree, the substitution decomposition tree (SDT), built from
simple and monotone permutations. We show that the leading order in $\alpha'$ of $Z$-integrals of the form $Z_{\rm id}(\gamma)$ is fully determined by the SDT associated to the ordering $\gamma$. Monotone nodes and internal edges give field-theory amplitudes and propagators respectively, while simple nodes give finite $Z$-integrals, which are multiple zeta values.
The leading power of $\alpha'$ in the $Z$-integral expansion is controlled by a separation distance $d_\gamma$,
which we propose as a new statistic on the set of orderings. Motivated by the physics of scattering amplitudes, we also
introduce a packing problem in the space of orderings such that the distance between orderings is non-zero, and obtain a greedy lower bound for the size of the packing.

}

\begin{document}
\maketitle
\addtocontents{toc}{\protect\setcounter{tocdepth}{1}}
\numberwithin{equation}{section}

\section{Introduction}\label{sec:intro}

Scattering amplitudes of gluons in a $U(N)$ Yang--Mills theory are notoriously
complicated objects that depend on the color index, momentum and polarization
vector of each gluon, $\{{\tt a}_a, k_a^\mu, \epsilon_a^\mu\}$. An important
simplification is achieved by the \emph{color decomposition} (see
\cite{Dixon:1996wi} for a review), which expresses the $n$-gluon amplitude as 
\begin{equation}
    {\cal A}^{\rm gluons}_n(\{k_a,\epsilon_a,{\tt a}_a\})
    = \sum_{\alpha\in S_n/\mathbb{Z}_n}
    {\rm Tr}\left(T^{{\tt a}_{\alpha_1}}T^{{\tt a}_{\alpha_2}}\cdots T^{{\tt a}_{\alpha_n}}\right)
    A_n(\alpha_1,\alpha_2,\ldots,\alpha_n).
\end{equation}
All color information is contained in the traces of products of the generators
$T^{\tt a}$ in the fundamental representation. The partial amplitudes
$A_n(\alpha_1,\ldots,\alpha_n)$ carry no $U(N)$ information and are computed by
summing over Feynman diagrams that are planar with respect to the ordering
$\alpha$. The sum runs over all permutations of the $n$ labels modulo cyclic
shifts, $S_n/\mathbb{Z}_n$. Moreover, partial amplitudes are invariant, up to a
sign, under reversal of the ordering,
$A_n(\alpha_1,\ldots,\alpha_n)=(-1)^n A_n(\alpha_n,\ldots,\alpha_1)$. It is
therefore natural to identify orderings related by a reflection and to take the
set of orderings to be $S_n/D_n$, where $D_n$ is the dihedral group. Hence there
are $(n-1)!/2$ distinct orderings of $n$ particles.

The notion of an ordering is useful in any theory with a $U(N)$ (or $SU(N)$)
structure. In this work we consider two further examples. The first is the
biadjoint scalar theory, which has a $U(N)\times U(\tilde N)$
structure\footnote{The term \emph{color} is usually reserved for gauge groups,
while \emph{flavor} is used for global symmetries. Here we do not make this
distinction.}, so its amplitudes admit a double color decomposition. The
resulting partial amplitudes are denoted by $m(\alpha,\beta)$, where $\alpha$
and $\beta$ are a pair of orderings, and are computed by summing over cubic
Feynman diagrams that are planar with respect to both orderings \cite{Cachazo:2013iea}.

The second example is known as $Z$-theory. Although it is not a standalone
theory, its amplitudes are string-theory integrals that serve as building blocks
for a wide variety of string amplitudes
\cite{Broedel:2013tta,Carrasco:2016ldy,Mafra:2016mcc}.

$Z$-integrals depend on two orderings and we use the shorthand $Z_\alpha(\beta)$. Unlike in the biadjoint scalar theory,
the two orderings play different roles: $\alpha$ specifies the integration
domain, while $\beta$ specifies the Parke--Taylor factor in the integrand.
Nevertheless, it was shown in \cite{Broedel:2013tta,Mafra:2016mcc,Gao:2017dek,Mafra:2022wml} that, in an expansion around $\alpha'=0$,
\begin{equation}\label{dZeroIntro}
    Z_\alpha(\beta) = \frac{1}{(\alpha')^{n-3}}\, m(\alpha,\beta)
    + {\cal O}\big((\alpha')^{-(n-4)}\big).
\end{equation}
When $m(\alpha,\beta)=0$, however, \eqref{dZeroIntro} says nothing about the leading
behavior of $Z_\alpha(\beta)$. Several algebraic techniques for computing the $\alpha'$ expansion have been proposed in the literature, e.g., by using a Berends-Giele recursion \cite{Mafra:2016mcc,Mafra:2022wml}. Understanding the structure of the leading term for any pair of orderings using a diagrammatic technique is one of the main motivations for this work. 

Our main tool is the \emph{substitution decomposition tree} (SDT) of a
permutation, developed in \cite{Albert:2005} in 2005. In a nutshell, given a reference
permutation, usually taken to be the identity $12\cdots n$, any permutation
$\per$ can be deconstructed as follows. One identifies increasing or
decreasing sequences in $\per$, called \emph{monotones}, and replaces each of
them by a placeholder. Repeating this eventually produces \emph{simple
permutations}, which are in turn replaced by placeholders. The process is recursively applied and a tree is constructed  in which the vertices are the sequences substituted along the way; this tree is the SDT of
$\per$.

We make the connection between orderings and permutations by using the cyclic invariance
to bring label $n$ to the end of an ordering, $\gamma=(\per,n)$, and treating the remaining
$n-1$ labels as the permutation $\per$. By the SDT of the ordering $\gamma$ we mean
$\SDT(\per)$ with the label $n$ drawn as a trunk above its root.

We show that the leading term of $Z_{\rm id}(\gamma)$ can be read off directly
from SDT$(\per)$, with $\gamma = (\per ,n)$. In particular, the leading power of $\alpha'$ is
$-(n-3-d_\gamma)$, where $d_\gamma$ is a ``distance'' between $\gamma$ and the
identity, computed from the simple permutations in SDT$(\per)$.
Orderings with $d_\gamma=0$ give leading terms of the form \eqref{dZeroIntro} ($Z_\alpha(\beta)$ is connected to $Z_{\rm id}(\gamma)$ by relabeling), while
orderings at the maximal distance, $d_\gamma=n-3$, give integrals that are finite
as $\alpha'\to 0$ and evaluate to multiple zeta values (MZVs). Orderings at
maximal distance have an SDT consisting of a single node, which is a simple
permutation, and the corresponding $Z$-integrals are the cell-zeta values
introduced by Brown \cite{Brown:2009qja}. The simplest example is  $Z_\id(2\,4\,1\,3\,5)=\zeta_2+{\cal O}(\alpha')$.

The quantity $d_\gamma$ is more aptly called a \emph{separation distance}: any
ordering $\gamma=(\per , n)$ that shares even a single cubic tree with the identity has
$d_\gamma=0$. In other words, from this viewpoint orderings can overlap. Since
$d_\gamma$ detects whether two orderings overlap, it is natural to ask how many
mutually non-overlapping orderings can coexist. We say that $k$ orderings form a
\emph{packing} if all their pairwise distances are nonzero, and we introduce the
\emph{planar packing problem}: determine the size of the largest packing of
orderings of $n$ points. A simple greedy argument shows that this size is
asymptotically bounded below by $\exp(n\log n - 2.76\,n)$, to be compared with
the total number of orderings, $(n-1)!/2 = \exp(n\log n - n + O(\log n))$.

This work is organized as follows. In section~\ref{sec:SDT} we review simple
permutations and SDTs, and use them to define the distance $d_\gamma$ between an
ordering and the identity. We also show that, in the absence of simple nodes, SDTs are equivalent to the polygon
decompositions of the diagrams introduced in \cite{Cachazo:2013iea} to compute
$m(\alpha,\beta)$. Everything is illustrated with the running example $\gamma_A=(\per_A,12)$ with
\be\label{running}
%\per_A=(1,3,6,5,9,7,8,12,11,10,2,4)\,
\per_A= 11\; 10\; 2\; 4\; 1\;3\;6\;5\;9\;7\;8\,,
\ee
whose SDT contains a simple node and several monotone nodes, and with a second
example, $\gamma_{B}=(\per_B,13)$ with 
\begin{equation}\label{running2}
\per_B=10\;12\;2\;4\;1\;5\;3\;8\;6\;9\;7\;11\,,
\end{equation}
whose SDT has three simple nodes. In
section~\ref{sec:Z} we review $Z$-integrals. In section~\ref{sec:leading} we show
that the leading term of $Z_\id(\gamma)$ factorizes according to the SDT of
$\gamma$, and collect the finite $Z$-integrals for $n\le 8$. In section~\ref{sec:distance} we show that $d_\gamma$ admits an equivalent definition
in terms of cubic trees, which justifies its name, a formula for the number $\cN_{n,d}$ of orderings at distance $d$, and
study its large-$n$ distribution. In section~\ref{sec:packing} we introduce the
planar packing problem and give the greedy bound. We end with a discussion in section~\ref{sec:discussion}, including a proposal for an
effective field theory, obtained by truncating the $Z$-theory equation of motion whose
Feynman rules reproduce the rules of section~\ref{sec:leading}.

\section{Substitution Decomposition Trees}\label{sec:SDT}

The combinatorial structure we need was developed in the early 2000s. Simple permutations and the substitution
decomposition were studied in the context of permutation patterns
\cite{Albert:2003,Albert:2005,Brignall:2008}. In this section we review the mathematical concepts in
section~\ref{subsec:SDT} and show in section~\ref{subsec:CHY} that the SDT, in cases where there are no simple nodes, can be nicely connected with the polygon decomposition of CHY diagrams introduced in \cite{Cachazo:2013iea}.

\subsection{Simple permutations, SDTs and the distance}\label{subsec:SDT}

Throughout, permutations are written in one-line notation. The central idea of this construction centers on when consecutive positions map onto consecutive values.  Consider first an example: the permutation $\per=2\,4\,3\,5\,8\,1\,7\,6$ maps the
consecutive positions $1,2,3,4$ onto the consecutive values $2,3,4,5$.

\begin{defn}
Let $\pi$ be a permutation of $\{1,\ldots,m\}$. An interval of positions $I=[a,b]$
is a \emph{block} of $\pi$ if $\pi(I)=\{\pi(a),\ldots,\pi(b)\}$ is also an interval
$[c,d]$. The singletons and $[1,m]$ are always blocks; we call them \emph{trivial}.
A permutation is \emph{simple} if all its blocks are trivial.
\end{defn}

Thus $\{1,2,3,4\}$ is a block of $2\,4\,3\,5\,8\,1\,7\,6$, which is therefore not simple. The
permutations $1$, $12$, $21$, $2413$, and $3142$ are simple, and in fact are all
the simple permutations of length at most $4$; there are none of length $3$.
Simple permutations are interesting and useful both in pure combinatorics and in
applications; see \cite{Brignall:2008} for a survey. Their enumeration was studied in
\cite{Albert:2003} (sequence A111111 in \cite{OEIS}); the number $s_m$ of simple
permutations of length $m\ge 4$ is
\be\label{simplecount}
s_4,s_5,s_6,\ldots = 2,\,6,\,46,\,338,\,2926,\,28146,\,298526,\ldots,
\qquad s_m = \frac{m!}{e^2}\Big(1-\frac{4}{m}+{\cal O}(m^{-2})\Big).
\ee

Simple permutations, together with the monotone permutations introduced below, label the internal nodes of the SDT. 
We next need to define the operation that relates children to their parent in the tree, this is the operation of \emph{inflation}.  We first illustrate inflation with an example.  The inflation of $\pi=2413$ by $\sigma_1=132, \sigma_2=1, \sigma_3=312, \sigma_4=21$ is constructed as follows.  For each $i$, $\pi(i)$ will be replaced by a block given by $\sigma_i$ with shifted values.  Since $\pi(3)=1$, the block for $\sigma_3$ receives the smallest values $\{1,2,3\}$ in the order $312$.  Since $\pi(1)=2$, we shift $\sigma_1$'s values to come next while keeping the same relative order, resulting in $465$.  Since $\pi(4)=3$, we shift $\sigma_4$ to obtain $87$, and then finally we shift $\sigma_2$, resulting in $9$.  Putting these pieces together in the order of $\sigma$ we get that the inflation is $4
\,6\,5\,9\,3\,1\,2\,8\,7$.

In general, we have the following definition.
\begin{defn}
    Given a permutation $\pi$ of length $k$ and permutations $\sigma_1, \sigma_2, \ldots, \sigma_k$, the \emph{inflation} $\pi[\sigma_1,\ldots,\sigma_k]$ is the permutation obtained by replacing entry $\pi(i)$ by a block with the pattern of $\sigma_i$ such that the relative order of the blocks is given by $\pi$. 
\end{defn}

We saw above the example $2413[132,1,312,21]=4\,6\,5\,9\,3\,1\,2\,8\,7$.
Conversely, collapsing
a block to a single point is called \emph{deflation}.
It was shown in \cite{Albert:2005} that every permutation can be written as an
inflation $\pi[\sigma_1,\ldots,\sigma_k]$ of a simple permutation $\pi$ which is
uniquely determined, and that the $\sigma_i$ are also unique when $k\ge 4$. When
$\pi=12$ or $21$ uniqueness fails: for example,
\be\label{redundant}
5\,6\,3\,4\,1\,2 = 21[12,3412]=21[3412,12] = 21[12,21[12,12]] = 21[21[12,12],12]\,.
\ee
There is more than one way to deal with this lack of uniqueness.

For the approach that we will mostly use, note that collecting iterated inflations by $21$ always produces a decreasing permutation
$k\cdots 21$, and collecting those by $12$ produces an increasing permutation $12\cdots k$.  For
example, $5\,6\,3\,4\,1\,2 = 321[12,12,12]$. We call increasing and decreasing permutations \emph{monotone} permutations and
denote them by $\dec_k := k\cdots 21$ and $\inc_k := 12\cdots k$.  We will omit the subscript when it is clear from context as it is in the context of our inflation notation and the SDTs themselves.  Uniqueness is then restored by collecting as many factors as possible
\cite{Albert:2005,Brignall:2008}:

\begin{prop}\label{prop:unique}
Every permutation $\pi$ of length at least 2 can be uniquely written as
$\pi = \tau[\sigma_1, \ldots, \sigma_k]$ where exactly one of the following holds:
\begin{itemize}
    \item $\tau$ is a simple permutation of length $k\ge 4$;
    \item $\tau = \inc_k$ for some $k\ge 2$, and no $\sigma_i$ is itself an inflation of $12$;
    \item $\tau = \dec_k$ for some $k\ge 2$, and no $\sigma_i$ is itself an inflation of $21$.
\end{itemize}
\end{prop}

Another approach, rather than collecting iterating inflations by $21$, chooses a preferred way of iterating among all possibilities.  This is done in \cite{Albert:2005} by restricting so that inflations of the form $21[\sigma_1, \sigma_2]$ must have that $\sigma_1$ does not deflate to $21$ and likewise that inflations of the form $12[\sigma_1,\sigma_2]$ must have that $\sigma_1$ does not deflate to $12$.

Thirdly, we could choose to view this lack of uniqueness as a feature rather than a bug.  The number of ways $\inc_k[\sigma_1, \ldots, \sigma_k]$ can be written as an iteration of $12$ inflations is given by the Catalan numbers as it is the same as the number of binary trees with $k$ leaves.  We will see in section~\ref{subsec:CHY} that these ways will correspond to the Catalan many ways of triangulating each polygon in the CHY diagram.

Returning to proposition~\ref{prop:unique}, iterating the proposition on each $\sigma_i$ defines the SDT.

\begin{defn}\label{def:SDT}
The \emph{substitution decomposition tree} $\SDT(\pi)$ is the plane rooted tree
defined recursively as follows.  
\begin{itemize}
    \item If $\pi=1$, $\SDT(\pi)$ is the tree consisting of a single leaf.
    \item If $\pi=\tau[\sigma_1,\ldots,\sigma_k]$ is the decomposition of $\pi$ according to proposition~\ref{prop:unique}, then $\SDT(\pi)$ is a root labelled by $\tau$ whose children, in order, are the roots of $\SDT(\sigma_1),\ldots,\SDT(\sigma_k)$.
\end{itemize}
An internal node of $\SDT(\pi)$ is called \emph{simple} if its label is simple of length at least 4, and 
\emph{increasing} ($\inc$) or \emph{decreasing} ($\dec$) if its label is increasing or decreasing respectively.
Increasing and decreasing nodes are collectively called \emph{monotone}. The
\emph{degree} $k_v$ of a node $v$ is its number of children.
\end{defn}

Note that $12$ and $21$ are simple permutations but we count them as monotone nodes; simple nodes correspond to simple permutations of length at least $4$.
By construction no child of an $\inc$ node is an $\inc$ node and no child of a
$\dec$ node is a $\dec$ node, and these are the only constraints: by proposition~\ref{prop:unique} any such plane
tree is the SDT of exactly one permutation.

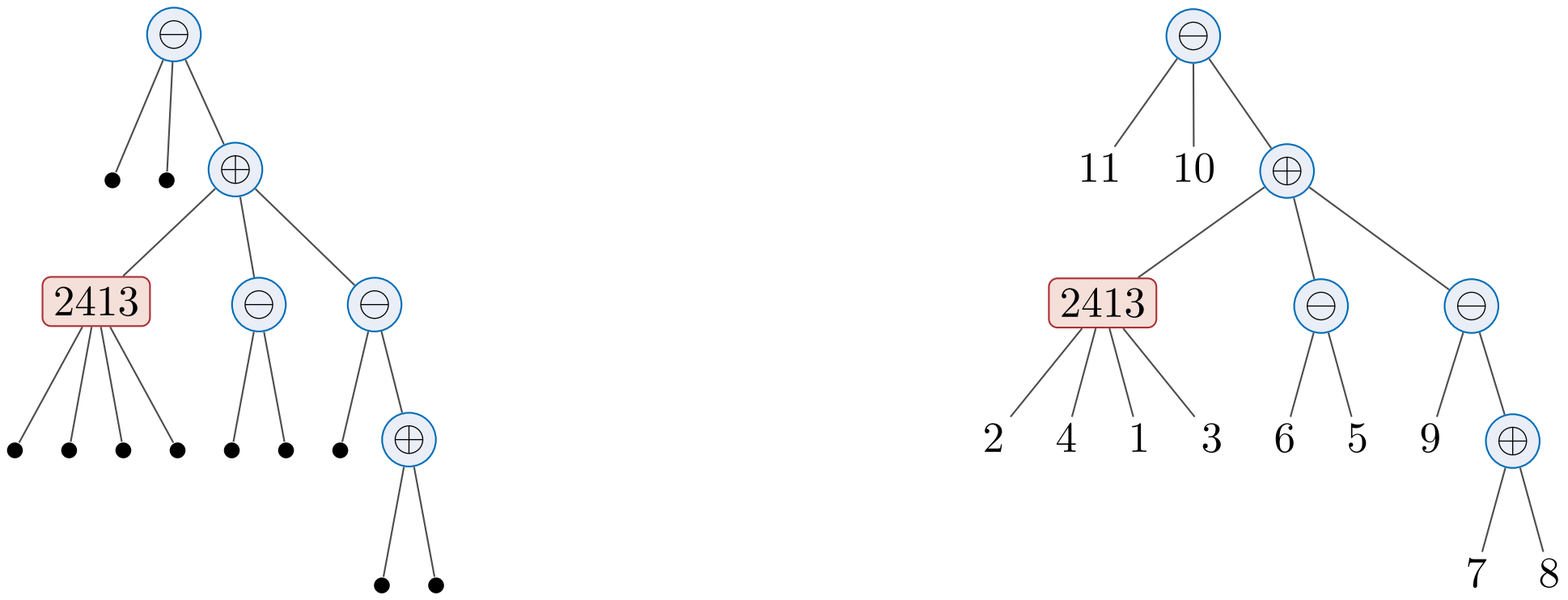
\begin{figure}[t]
\centering
\begin{subfigure}[b]{0.45\textwidth}\centering
\begin{forest} sdt, for tree={s sep=3mm},
  where n children=0{circle, fill=black, inner sep=1.3pt}{}
[$\dec$, mono
  [{}]
  [{}]
  [$\inc$, mono
    [$2413$, simple [{}] [{}] [{}] [{}]]
    [$\dec$, mono [{}] [{}]]
    [$\dec$, mono [{}] [$\inc$, mono [{}] [{}]]]]]
\end{forest}
\caption{$\SDT(\per_A)$ as defined.}
\label{fig:SDTexample-a}
\end{subfigure}
\hfill
\begin{subfigure}[b]{0.45\textwidth}\centering
\begin{forest} sdt, for tree={s sep=3mm}
[$\dec$, mono
  [$11$]
  [$10$]
  [$\inc$, mono
    [$2413$, simple [$2$] [$4$] [$1$] [$3$]]
    [$\dec$, mono [$6$] [$5$]]
    [$\dec$, mono [$9$] [$\inc$, mono [$7$] [$8$]]]]]
\end{forest}
\caption{With the leaves labelled by $\per_A$.}
\label{fig:SDTexample-b}
\end{subfigure}
\caption{The SDT of the permutation in the running example
$\per_A=11\,10\,2\,4\,1\,3\,6\,5\,9\,7\,8
=\dec\big[1,\,1,\,\inc[2413,\,\dec[1,1],\,\dec[1,\inc[1,1]]]\big]$. The decomposition is derived in \eqref{runningSDT}.
(a) As defined, the leaves carry no labels; the tree nevertheless determines $\per_A$.
(b) Writing the entries of $\per_A$ on the leaves, read from left to right.}
\label{fig:SDTexample}
\end{figure}

Another important observation concerns leaf labels.  As defined, the SDT does not have leaf labels.  However, by construction the SDT contains all the information of the permutation.  Furthermore, the leaves correspond to the instances where the base case in the definition was applied, that is to the blocks of size 1 of the permutation, or equivalently simply to the elements of the permutation.  Thus, the elements of the permutation are canonically identified with the leaves and it is often convenient to write the permutation itself on the leaves, which we will do in our illustrations (see figure~\ref{fig:SDTexample} for an example).

\begin{figure}[t]
\centering
\begin{subfigure}[b]{0.48\textwidth}\centering
\begin{forest} sdt
[$12$
  [$\dec$, mono
    [$11$]
    [$10$]
    [$\inc$, mono
      [$2413$, simple [$2$] [$4$] [$1$] [$3$]]
      [$\dec$, mono [$6$] [$5$]]
      [$\dec$, mono [$9$] [$\inc$, mono [$7$] [$8$]]]]]]
\end{forest}
\caption{$\gamma_A=(\per_A,12)$, $d_{\gamma_A}=2$.}
\label{fig:runningA}
\end{subfigure}
\hfill
\begin{subfigure}[b]{0.48\textwidth}\centering
\begin{forest} sdt
[$13$
  [$2413$, simple
    [$10$]
    [$12$]
    [$\inc$, mono
      [$24153$, simple [$2$] [$4$] [$1$] [$5$] [$3$]]
      [$3142$, simple [$8$] [$6$] [$9$] [$7$]]]
    [$11$]]]
\end{forest}
\caption{$\gamma_B=(\per_B,13)$, $d_{\gamma_B}=7$.}
\label{fig:runningB}
\end{subfigure}
\caption{The SDTs of the running examples, with
$\per_A=11\,10\,2\,4\,1\,3\,6\,5\,9\,7\,8$ and $\per_B=10\,12\,2\,4\,1\,5\,3\,8\,6\,9\,7\,11$.
The trunks $12$ and $13$ are drawn, respectively, on top and the leaves carry the original labels; reading them
from left to right gives $\per_A$ and $\per_B$. (a) The only simple node is $2413$, of
degree $4$, so $d_{\gamma_A}=2$; all other nodes are monotone. (b) There are three simple nodes, with
patterns $2413$, $24153$ and $3142$ and degrees $4$, $5$ and $4$, joined by an $\inc$ node of
degree $2$, so $d_{\gamma_B}=2+3+2=7$.}
\label{fig:running}
\end{figure}
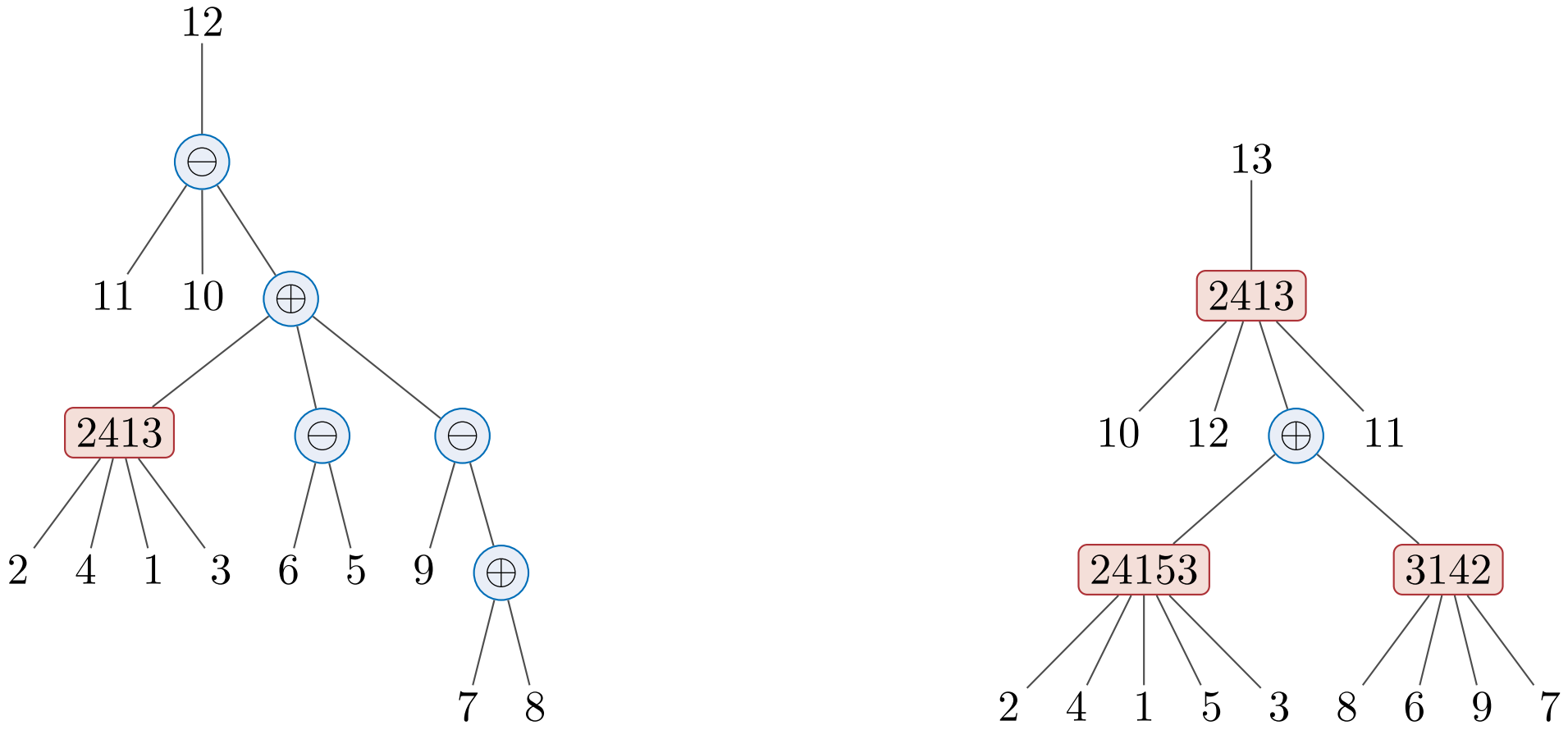

There is an equivalent formulation that is particularly convenient for computations.
A block $I$ is \emph{strong} if for every other block $J$ one has $J\subseteq I$,
$I\subseteq J$ or $I\cap J=\emptyset$. The strong blocks, ordered by inclusion,
form exactly the tree $\SDT(\pi)$ (without labels): each internal node corresponds to
the strong block given by the positions of its descendant leaves. All strong blocks
of a permutation of length $m$ can be computed in $O(m)$ time
\cite{Bergeron:2008}. Given the tree, the type of a node $v$ is decided in
$O(k_v)$ time, where $k_v$ is the degree of the node $v$, by choosing one representative value in each child and checking
whether these representatives are increasing, decreasing, or neither. Since the
SDT has at most $2m-1$ nodes, the type of every node is obtained in $O(m)$ time, and thus the tree without labels can be computed in $O(m)$ time. The full set of labels, however, is a bit more complicated. We can use the same algorithm as above to find a representative for a label, which is a label with the same relative order as the permutation, but not the same. For example, in Figure \ref{fig:runningB}, the top simple node has label 2413, but a representative would be 10 12 $x$ 11 where $x \in \{1, \ldots , 9\}$. This algorithm can be done in $O(m)$ time. However, to get from there to the actual labels, we need to normalize the labels. Such \emph{coordinate compression} takes $O(k_v \log k_v)$ for each node \cite{Li:AAoA}, which gives a total complexity for the whole tree with labels as $O(m \log m)$.

\paragraph{From orderings to permutations.}
So far we have discussed permutations, with no extra symmetries, while we are
interested in orderings, i.e.\ elements of $S_n/D_n$. We first forget the reflection
symmetry, which is reinstated by dividing by $2$ in all enumerative results. To fix
the cyclic symmetry we use it to set $\alpha_n=n$. The remaining entries form a
permutation of $\{1,\ldots,n-1\}$, i.e.,
$\per \in S_{n-1}$. To make the discussions easier to follow, we use letters from the beginning of the Greek alphabet, $\alpha,\beta,\gamma$, to denote orderings and from the second half, $\pi,\rho,\sigma$ to denote permutations.  

For an ordering $\alpha=(\per,n)$, we define the SDT of the ordering $\alpha$ as $\SDT(\per )$ drawn with an
extra \emph{trunk} attached to the root that represents the label $n$, and with leaves
labeled by the original labels (see figure \ref{fig:running}). A reflection of $\alpha$ replaces $\per$ by its
reverse, whose SDT is the mirror image, with $\inc\leftrightarrow\dec$ and reflection on simple nodes, so the reflection symmetry is well behaved in this context.

\begin{defn}\label{def:distance}
The \emph{distance} of an ordering $\gamma$ from the identity (equivalently, the distance of a permutation $\per$ from the identity) is 
\be\label{distanceSDT}
d_{\gamma} := \!\!\!\!\! \sum_{v\,\in\, \SDT(\per)\ {\rm simple}}\!\!\!\!\!\!\!\!\!\!\!\!\! (k_v-2)\,.
\ee
where $k_v$ is the degree of the simple node $v$.

More generally, for two orderings $\alpha,\beta$ we set $d(\alpha,\beta):=d_{\gamma}$
with $\gamma=\alpha^{-1}\circ\beta$, i.e.\ the result of relabelling so that
$\alpha$ becomes the identity.
\end{defn}

The name \textit{distance} will be justified in section~\ref{sec:distance}, where we show that
$d_\gamma$ is also the minimal number of internal edges that must be contracted in a cubic
tree planar with respect to $\gamma$ to make it planar with respect to the identity.
Since $k_v\le n-1$, one has $0\le d_\gamma\le n-3$; the upper bound is saturated if and
only if $\gamma=(\per ,n)$ with $\per$ simple. Also, $d_\gamma=1$ never occurs, because there are
no simple permutations of length $3$.

\paragraph{Running examples.}
Let us apply these definitions to the running example $\gamma_A=(\per_A,12)$ of
\eqref{running}, with
\be
\per_A = 11\;10\;2\;4\;1\;3\;6\;5\;9\;7\;8\,.
\ee
The first two entries, $11$ and $10$, are larger than all the entries that follow them,
so $\per_A$ is a decreasing inflation: $\per_A=\dec[\,1,\,1,\,\rho_A\,]$, where
$\rho_A$ corresponds to the block $2\,4\,1\,3\,6\,5\,9\,7\,8$ which occupies positions $3$ to $11$ and carries the values
$\{1,\ldots,9\}$. (In terms of the ordering, $\{1,\ldots,9\}$ is consecutive in both
$\gamma_A$ and the identity.) In turn, this block splits into the blocks
$2413\,|\,65\,|\,978$, carrying the values $\{1,2,3,4\}$, $\{5,6\}$ and
$\{7,8,9\}$. These blocks appear in increasing order, so $\rho_A$ is an increasing
inflation with three children. The first block has the simple pattern $2413$, the
second is $21$, and the third has pattern $312=21[1,12]$. Hence
\be\label{runningSDT}
\per_A = \dec\Big[\,1,\ 1,\ \inc\big[\,2413,\ \dec[1,1],\ \dec[1,\inc[1,1]]\,\big]\Big]\,.
\ee
The SDT is shown in figure~\ref{fig:runningA}. There is a single simple node, of
degree $4$, so $d_{\gamma_A}=2$. All other nodes are monotone.

Similarly, for the second running example $\gamma_B=(\per_B,13)$ of \eqref{running2},
with
\be
\per_B = 10\;12\;2\;4\;1\;5\;3\;8\;6\;9\;7\;11\,,
\ee
no initial segment of $\per_B$ has all its entries larger, or all smaller, than the
entries that follow it, so the root of the SDT is not monotone. The entries at positions
$3$ to $11$, $2\,4\,1\,5\,3\,8\,6\,9\,7$, carry the values $\{1,\ldots,9\}$ and form a block
$\rho_B$. (In terms of the ordering, $\{1,\ldots,9\}$ is consecutive in both $\gamma_B$ and
the identity.) Deflating it to a point leaves the pattern of $10\;12\;\rho_B\;11$, which is
the simple permutation $2413$, so $\per_B=2413[\,1,\,1,\,\rho_B,\,1\,]$. In turn, $\rho_B$
splits into the blocks $24153\,|\,8697$, carrying the values $\{1,\ldots,5\}$ and
$\{6,\ldots,9\}$. These appear in increasing order, so $\rho_B$ is an increasing inflation
with two children, with the simple patterns $24153$ and $3142$. Hence
\be\label{runningSDTB}
\per_B = 2413\Big[\,1,\ 1,\ \inc\big[\,24153,\ 3142\,\big],\ 1\,\Big]\,.
\ee
The SDT is shown in figure~\ref{fig:runningB}. There are three simple nodes, of degrees
$4$, $5$ and $4$, so $d_{\gamma_B}=2+3+2=7$. The only monotone node is the $\inc$ node of
degree $2$.

\subsection{Connection to CHY diagrams and polygon decompositions}\label{subsec:CHY}

Given two orderings $\alpha$ and $\beta$, the CHY diagram \cite{Cachazo:2013iea} is
obtained by placing the labels on the boundary of a disk in the order $\alpha$ and
joining them by a closed path following $\beta$. We always take $\alpha=\id$, so the
diagram of $\gamma$ is drawn by placing $1,2,\ldots,n$ clockwise and joining
$\gamma_1\to\gamma_2\to\cdots\to\gamma_n\to\gamma_1$.

In \cite{Cachazo:2013iea}, it was noticed that $m(\id,\gamma)$ does not identically vanish if and only if the corresponding diagram can be drawn so that the chords produce a set of polygons connected only by their vertices. Each such vertex corresponds to a pole in the amplitude and each polygon to a lower point amplitude with some particles off-shell. 

Each polygon has an ordering induced by the parent ordering $\gamma$. The polygon can be traversed in the same orientation as the identity on the circle or in reverse. The polygons and their orientations correspond to the monotone nodes and the order ($\inc$) or reversed order ($\dec$). 

\begin{figure}[t]
\centering
\begin{subfigure}[b]{0.48\textwidth}\centering
\begin{tikzpicture}
  \def\R{2.0}
  % labels 1,...,8 placed clockwise in the identity ordering
  \foreach \i in {1,...,8}{
    \pgfmathsetmacro{\ang}{90-45*(\i-1)}
    \coordinate (p\i) at (\ang:\R);
    \node[font=\footnotesize] at (\ang:\R+0.33) {$\i$};}
  % self-intersections of the path = vertices shared by two polygons
  \coordinate (X) at (intersection of p1--p4 and p2--p7);
  \coordinate (Y) at (intersection of p2--p7 and p5--p8);
  % polygons
  \fill[NavyBlue!18]    (p1)--(X)--(Y)--(p8)--cycle;
  \fill[ForestGreen!22] (X)--(p4)--(p3)--(p2)--cycle;
  \fill[Orange!25]      (Y)--(p7)--(p6)--(p5)--cycle;
  \draw[black!35] (0,0) circle (\R);
  \draw[thick, black!80] (p1)--(p4)--(p3)--(p2)--(p7)--(p6)--(p5)--(p8)--cycle;
  \foreach \i in {1,...,8} \fill (p\i) circle (1.6pt);
  \fill[Maroon] (X) circle (2pt) node[above left=-1pt, font=\scriptsize, text=Maroon] {$s_{234}$};
  \fill[Maroon] (Y) circle (2pt) node[below left=-1pt, font=\scriptsize, text=Maroon] {$s_{567}$};
\end{tikzpicture}
\caption{Polygon decomposition.}
\end{subfigure}
\hfill
\begin{subfigure}[b]{0.48\textwidth}\centering
\begin{forest} sdt, for tree={s sep=4mm}
[$8$
  [$\inc$, mono, fill=NavyBlue!18
    [$1$]
    [$\dec$, mono, draw=ForestGreen, fill=ForestGreen!22,
      edge label={node[midway,left,font=\scriptsize,text=Maroon]{$s_{234}$}} [$4$] [$3$] [$2$]]
    [$\dec$, mono, draw=Orange, fill=Orange!25,
      edge label={node[midway,right,font=\scriptsize,text=Maroon]{$s_{567}$}} [$7$] [$6$] [$5$]]]]
\end{forest}
\vspace{6mm}
\caption{Substitution decomposition tree.}
\end{subfigure}
\caption{The ordering $\gamma=(\per,8)$ with $\per=1\,4\,3\,2\,7\,6\,5$, for which
$m(\id,\gamma)\neq0$. (a) The labels are placed on a circle following the identity and
joined following $\gamma$. The path crosses itself twice, splitting into three squares
connected only through the crossing points. Each crossing is a pole shared by both
orderings, and each polygon corresponds to the node of the SDT of the same color in (b):
the blue square is traversed in the same orientation as the identity ($\inc$), and the
green and orange ones in the opposite orientation ($\dec$). Each square has two
triangulations, giving the $2^3=8$ terms of \eqref{mexample}.}
\label{fig:mnonzero}
\end{figure}
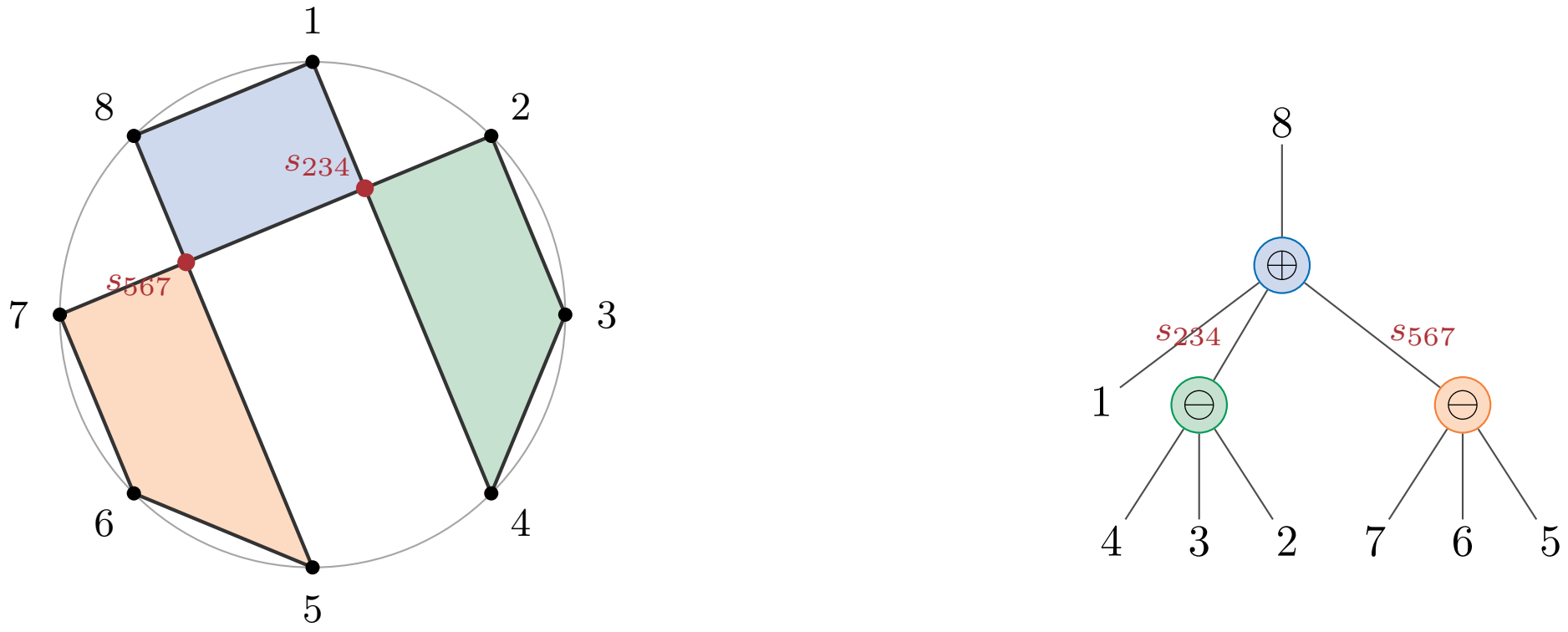
For example, for $\gamma=(\per,8)$ with $\per=1\,4\,3\,2\,7\,6\,5
=\inc\big[1,\dec[1,1,1],\dec[1,1,1]\big]$, shown in figure~\ref{fig:mnonzero}, the two
crossings give the poles $1/s_{234}$ and $1/s_{567}$, and each of the three squares contributes
the sum over its two triangulations. Hence, up to a global sign we have\footnote{The overall sign depends on the two orderings. From now on we will not consider the overall sign and we refer the reader to \cite{Cachazo:2013iea} for details on its definition.}
\be\label{mexample}
m(\id,\gamma)=\frac{1}{s_{234}\,s_{567}}
\left(\frac{1}{s_{1234}}+\frac{1}{s_{18}}\right)
\left(\frac{1}{s_{23}}+\frac{1}{s_{34}}\right)
\left(\frac{1}{s_{56}}+\frac{1}{s_{67}}\right).
\ee

\subsection{Redundancy and triangulations}

The connection to the CHY diagrams points to a direct connection between the different ways to triangulate the polygons and the non-uniqueness in the decomposition of permutations when $\inc$ and $\dec$ nodes are expanded into $12$ and $21$ without restrictions on their children.

A monotone node of degree $k$ is a $(k+1)$-gon on which the two
orderings agree, so any of its chords is shared. A full decomposition of $\inc_k$ into
binary inflations by $12$ is a complete bracketing of its $k$ children, e.g.
\be
\inc[\sigma_1,\sigma_2,\sigma_3] = 12\big[12[\sigma_1,\sigma_2],\sigma_3\big]
=12\big[\sigma_1,12[\sigma_2,\sigma_3]\big],
\ee
and the $C_{k-1}=\frac{1}{k}\binom{2k-2}{k-1}$ bracketings are in bijection with the
triangulations of the $(k+1)$-gon (similarly for $\dec_k$ and $21$).

\section{Review of Z-Integrals}\label{sec:Z}

$Z$-integrals were introduced in \cite{Broedel:2013tta} as the building blocks of
tree-level open superstring amplitudes, and later interpreted as the amplitudes of
$Z$-theory \cite{Carrasco:2016ldy,Mafra:2016mcc}, an effective theory of bi-colored scalars
transforming under $U(N)\times U(\tilde N)$, whose tree-level double partial amplitudes are
the $Z_\alpha(\beta)$. Its equation of motion, constructed in \cite{Mafra:2016mcc},
contains the cubic interaction of the biadjoint scalar together with an infinite tower of
higher-order interactions, weighted by powers of $\alpha'$ and multiple zeta values. The
corresponding Berends--Giele recursion computes the $\alpha'$ expansion of
$Z_\alpha(\beta)$ order by order, and we return to it in section~\ref{sec:discussion}.

We are interested in
the $Z$-integrals
\be\label{ourZ}
Z_{\alpha_1\,\alpha_2\,\cdots\,\alpha_n}(\beta_1\,\beta_2\,\cdots\,\beta_n)
= \int_{D_{\alpha}}\frac{dz_1\,dz_2\cdots dz_n}{{\rm Vol}({\rm SL}(2,\mathbb{R}))}
\frac{\prod_{i<j}|z_i-z_j|^{\alpha' s_{ij}}}{\prod_{k=1}^n(z_{\beta_k}-z_{\beta_{k+1}})},
\ee
with $z_{\beta_{n+1}}:= z_{\beta_1}$, where the integration domain is
\be\label{Dalpha}
D_{\alpha}:=\{(z_1,z_2,\ldots,z_n)\in\mathbb{R}^n \,|\,
-\infty<z_{\alpha_1}<z_{\alpha_2}<\cdots<z_{\alpha_n}<\infty\}.
\ee
Recall the shorthand notation $Z_\alpha(\beta)$. Note that our definition
\eqref{ourZ} differs from that in \cite{Broedel:2013tta,Mafra:2016mcc} by a factor of
$(\alpha')^{n-3}$, so that the field-theory limit appears as the coefficient of the pole of
order $n-3$ in $\alpha'$. With this normalization, it was shown in
\cite{Mafra:2016ltu} that the leading order of the expansion around $\alpha'=0$ is
given by 
\begin{equation}\label{dZero}
    Z_\alpha(\beta) = \frac{1}{(\alpha')^{n-3}}\, m(\alpha,\beta)
    + {\cal O}\big((\alpha')^{-(n-4)}\big).
\end{equation}
whenever $m(\alpha,\beta)\neq 0$.

Relabeling particles, we can always take
the integration domain to be $D_\id$, and we focus on $Z_\id(\gamma)$. Our main claim is that the leading order of this expansion is controlled by
the distance \eqref{distanceSDT} and the SDT of $\gamma$:
\be\label{leadingpower}
Z_\id(\gamma) = (\alpha')^{-(n-3-d_\gamma)}\,\Big(\mathcal{Z}^{(0)}_\gamma + {\cal O}(\alpha')\Big),
\qquad \mathcal{Z}^{(0)}_\gamma\neq 0\,.
\ee
The coefficient $\mathcal{Z}^{(0)}_\gamma$ is computed in section~\ref{sec:leading}. For
$d_\gamma=0$ one has the most singular behavior, $(\alpha')^{-(n-3)}$, and
$\mathcal{Z}^{(0)}_\gamma=m(\id,\gamma)$ as in \eqref{dZero}. Each power of $1/\alpha'$ is
accompanied by an inverse kinematic invariant.

The opposite end of the spectrum is also interesting. When $d_\gamma=n-3$, i.e.\ when $\gamma=(\per,n)$ and
$\per$ is a simple permutation, the $Z$-integral is finite in the $\alpha'\to 0$
limit and its leading order is a pure number, independent of the $s_{ij}$. Fixing
$z_{n}=0$, $z_{n-2}=1$ and $z_{n-1}\to\infty$,
\be\label{finiteZ}
\lim_{\alpha'\to 0} Z_\id(\gamma)
=\int_{D^{\rm red}_{\id}}\frac{dz_1\,dz_2\cdots dz_{n-3}\,(z_{n-2}-z_{n-1})(z_{n-2}-z_{n})(z_{n-1}-z_{n})}
{(z_{\gamma_1}-z_{\gamma_{2}})(z_{\gamma_2}-z_{\gamma_{3}})\cdots (z_{\gamma_n}-z_{\gamma_{1}})}\,,
\ee
with the ${\rm SL}(2,\mathbb{R})$-reduced integration region
\be
D_{\id}^{\rm red} = \{ 0<z_1<z_2<\cdots < z_{n-3} < 1\}.
\ee
These are particular cell-zeta values in the sense of \cite{Brown:2009qja,Brown_2010}, which are
$\mathbb{Q}$-linear combinations of MZVs of weight $n-3$. They never vanish: on $D_\id$
every factor $z_a-z_b$ has a definite sign, so the integrand does not change sign. Since
cell zeta-values correspond to simple permutations of $n-1$ elements up to reversal symmetry, there
are $s_{n-1}/2$ of them.

\section{Leading Order of the $\alpha'$ Expansion from the SDT}\label{sec:leading}

In this section we show that the leading term of $Z_\id(\gamma)$ factorizes along the
SDT: each internal edge of the SDT contributes a propagator, each monotone node a
field-theory amplitude, and each simple node a cell-zeta value. To illustrate the
mechanism, we start with an example for a single internal edge, and then apply the method recursively to any general $\gamma$.

\subsection{Factorization on a block: an example}\label{subsec:example8}

\begin{figure}[t]
\centering
\begin{subfigure}[b]{0.34\textwidth}\centering
\begin{forest} sdt
[$8$
  [$3142$, simple
    [$6$]
    [$\inc$, mono
      [$1$] [$2$] [$3$] [$4$]]
    [$7$]
    [$5$]]]
\end{forest}
\caption{$\SDT(\per)$
with the trunk 8.}
\label{fig:example8-a}
\end{subfigure}
\hfill
\begin{subfigure}[b]{0.6\textwidth}\centering
\begin{forest} sdt, for tree={s sep=6mm}
[$\bullet$, text=NavyBlue
  [$\inc$, mono, edge={NavyBlue, thick}
    [$1$] [$2$] [$3$] [$4$]]]
\end{forest}
\hspace{1.2cm}
\begin{forest} sdt, for tree={s sep=3mm}
[$8$
  [$3142$, simple
    [$6$]
    [$\bullet$, text=NavyBlue, edge={NavyBlue, thick}]
    [$7$]
    [$5$]]]
\end{forest}
\caption{The two nodes after cutting the internal edge.}
\label{fig:example8-b}
\end{subfigure}
\caption{The ordering $\gamma=(\per,8)$ with $\per=6\,1\,2\,3\,4\,7\,5=3142[1,\inc[1,1,1,1],1,1]$.
(a) The SDT has a single internal edge, corresponding to the block $\{1,2,3,4\}$ and to
the pole $1/s_{1234}$. (b) Cutting it, each node sees the edge as an extra external leg $\bullet$
with momentum $k_\bullet=k_1+k_2+k_3+k_4$. The monotone node gives the five-point integral
$Z_{L\cup\{\bullet\}}$, with induced ordering $1\,2\,3\,4\,\bullet$, and the simple node gives
$Z_{R\cup\{\bullet\}}$, with induced ordering $6\,\bullet\,7\,5\,8$. }
\label{fig:example8}
\end{figure}
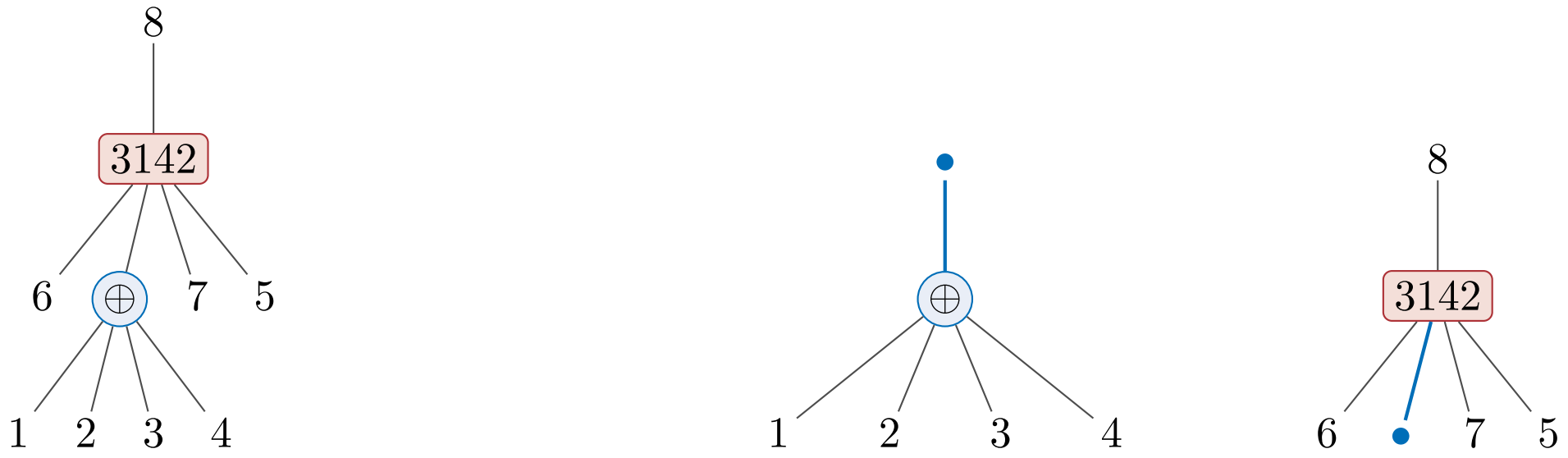

Consider $\gamma=(\per,8)$, for which $\per=6\;1\;2\;3\;4\;7\;5=3142[1,\inc[1,1,1,1],1,1]$.
The corresponding SDT has a single internal edge, separating $L=\{1,2,3,4\}$ from
$R=\{5,6,7,8\}$, and two nodes. Seen from either node, the internal edge is an additional
external leg, which we denote by $\bullet$, carrying the momentum flowing through the edge,
$k_\bullet:=k_1+k_2+k_3+k_4=-(k_5+k_6+k_7+k_8)$. The monotone node then has legs $1,2,3,4$
and $\bullet$, on which $\gamma$ induces the ordering $1\;2\;3\;4\;\bullet$. The simple node
has legs $5,6,7,8$ and $\bullet$, on which $\gamma$ induces $6\;\bullet\;7\;5\;8$, obtained
from $\gamma=6\;1\;2\;3\;4\;7\;5\;8$ by replacing the block $1\,2\,3\,4$ with $\bullet$.
The internal edge corresponds to the pole $1/s_{1234}=1/k_\bullet^2$. We now show that the
leading singular part of $Z_\id(\gamma)$ on $s_{1234}$ takes the form
$\frac{1}{\alpha's_{1234}}Z_LZ_R$, where $Z_L$ and $Z_R$ are two independent
$Z$-integrals associated to the two nodes (see figure~\ref{fig:example8}).

We use ${\rm SL}(2,\mathbb{R})$ to fix $z_1=0$, $z_{7}=1$ and $z_8=\infty$, so that
$0<z_2<z_3<z_4<z_5<z_6<1$. To control how far the subset $L$ is from $R$ we define
$u:= z_4/z_5$, together with cross-ratios for $L$,
\begin{equation}\label{crossratios}
x_1=0\,,\qquad x_2=\frac{z_2(z_5-z_4)}{z_4(z_5-z_2)}\,,\qquad x_3=\frac{z_3(z_5-z_4)}{z_4(z_5-z_3)}\,,\qquad x_4=1\,,
\end{equation}
so that $0<x_2<x_3<1$. When $u\to0$ all $z_i\to0$ for $i\in L$ while the $x_i$ remain
finite. Inverting \eqref{crossratios},
\begin{equation}
z_2=\frac{u\,z_5\,x_2}{1-u+ux_2}\,,\qquad z_3=\frac{u\,z_5\,x_3}{1-u+ux_3}\,,\qquad z_4=uz_5\,,
\end{equation}
and the measure becomes
\begin{equation}
   d\mu := \prod_{i=2}^6dz_i=J\,du\,dx_2\,dx_3\,dz_5\,dz_6\,,\qquad
   J=\frac{(1-u)^2u^2z_5^3}{(1-u+ux_2)^2(1-u+ux_3)^2}\,.
\end{equation}
The Parke--Taylor factor $\pt=\prod_{k=1}^n(z_{\gamma_k}-z_{\gamma_{k+1}})^{-1}$ times the
Faddeev--Popov factor ${\rm FP}=(z_1-z_7)(z_7-z_8)(z_8-z_1)$ becomes, up to an
overall sign,
\begin{equation}
    \pt\,{\rm FP}=\frac{1}{J}\,\frac{1}{u\,(-x_2)(x_2-x_3)(x_3-1)\,(1-z_5)\,z_6\,(1-u z_5)}\,,
\end{equation}
so that, combined with the measure, the two sets of variables separate cleanly:
\begin{equation}\label{PTFP}
d\mu\,\pt\,{\rm FP}=\frac{du}{u}\left(\frac{dx_2\,dx_3}{(-x_2)(x_2-x_3)(x_3-1)}\right)\left(\frac{dz_5\,dz_6}{(1-z_5)z_6}\right)\frac{1}{1-uz_5}\,.
\end{equation}
The first bracket is $d\mu\,\pt\,{\rm FP}$ of an independent five-point $Z$-integral
for the labels $L\cup\{\bullet\}$, with coordinates $x_1<x_2<x_3<x_4<x_\bullet$ gauge
fixed to $x_1=0$, $x_4=1$, $x_\bullet=\infty$. The second bracket is the analogous
factor for $R\cup\{\bullet\}$ with $z_\bullet<z_5<z_6<z_7<z_8$ and $z_\bullet=0$,
$z_7=1$, $z_8=\infty$.

The last ingredient is the Koba--Nielsen factor ${\rm KN}=\prod_{i<j}|z_i-z_j|^{\alpha' s_{ij}}$.
Recall that $k_\bullet=k_1+k_2+k_3+k_4$, so $k_\bullet^2=s_{1234}$, and define
$s_{a\bullet}:=(k_a+k_\bullet)^2$. Pairs $i,j\in L$ give
$$u^{\alpha' s_{1234}}z_5^{\alpha' s_{1234}}\prod_{i<j\in L}|x_i-x_j|^{\alpha' s_{ij}}(1+{\cal O}(u))\,,$$
pairs $i,j\in R$ give $\prod_{i<j\in R}|z_i-z_j|^{\alpha' s_{ij}}$, and mixed pairs give
$$|z_5|^{\alpha'\sum_{i\in L} s_{i5}}|z_6|^{\alpha'\sum_{i\in L} s_{i6}}(1+{\cal O}(u))\,.$$
Using $s_{1234}+\sum_{i\in L} s_{i5}= s_{5\bullet}$ and
$s_{1234}+\sum_{i\in L} s_{i6}=s_{6\bullet}$,
\begin{equation}\label{KNu}
    {\rm KN}= u^{\alpha' s_{1234}}\,z_6^{-\alpha' s_{1234}}\, {\rm KN}_{L\cup\{\bullet\}}\,{\rm KN}_{R\cup\{\bullet\}}\,\big(1+{\cal O}(u)\big)\,,
\end{equation}
where ${\rm KN}_{L\cup\{\bullet\}}=\prod_{i<j\in L}|x_i-x_j|^{\alpha's_{ij}}$ and
${\rm KN}_{R\cup\{\bullet\}}=\prod_{i<j\in R\cup\{\bullet\}}|z_i-z_j|^{\alpha's_{ij}}$.

Combining \eqref{PTFP} and \eqref{KNu} and putting the $u$ integrations last, the integral in this chart can be written as
\begin{equation}\label{uintegral}
    \int_0^1 du\,u^{\alpha' s_{1234}-1}\,\mathcal{G}(u)=\frac{\mathcal{G}(0)}{\alpha' s_{1234}}+ \int_0^1 du\,u^{\alpha' s_{1234}-1}\,\big(\mathcal{G}(u)-\mathcal{G}(0)\big)\,,
    \qquad \mathcal{G}(0)=Z_{L\cup\{\bullet\}}\,\tilde{Z}_{R\cup\{\bullet\}}\,,
\end{equation}
where $\tilde{Z}_{R\cup\{\bullet\}}$ is $Z_{R\cup\{\bullet\}}$ with the extra factor
$z_6^{-\alpha' s_{1234}}$ in the integrand. Here we have used a standard technique to isolate the  singularity by writing the integrand as $\mathcal{G}(u) = \left(\mathcal{G}(u)-\mathcal{G}(0)\right) +\mathcal{G}(0)$.

The first factor is the expected five-point
integral of the monotone node,
\begin{equation}
\begin{split}
    Z_{L\cup\{\bullet\}}= & \int_{0<x_2<x_3<1}\frac{dx_2\,dx_3\,|x_2|^{\alpha' s_{12}}|x_3|^{\alpha' s_{13}}|x_2-x_3|^{\alpha's_{23}}|x_2-1|^{\alpha' s_{24}}|x_3-1|^{\alpha's_{34}}}{(-x_2)(x_2-x_3)(x_3-1)}\\
    =\ & \frac{1}{\alpha'^2}\left(\frac{1}{s_{12}s_{34}}+\frac{1}{s_{12}s_{123}}+\frac{1}{s_{23}s_{123}}+\frac{1}{s_{23}s_{234}}+\frac{1}{s_{34}s_{234}}\right)+{\cal O}(\alpha'^{-1})\,,
\end{split}
\end{equation}
i.e.\ the sum over the five triangulations of the pentagon $(1,2,3,4,\bullet)$.

To deal with the extra factor in $\tilde{Z}_{R\cup\{\bullet\}}$, we write it as an
${\rm SL}(2,\mathbb{R})$-invariant integral over
$-\infty<z_\bullet<z_5<z_6<z_7<z_8<\infty$,
\begin{equation}\label{sl2rinv}
     \tilde{Z}_{R\cup\{\bullet\}}= \int \frac{dz_5\,dz_6\,dz_7\,dz_8\,dz_\bullet}{{\rm Vol}(\SL(2,\mathbb{R}))}
     \frac{\prod_{a<b\in R\cup\{\bullet\}}|z_a-z_b|^{\alpha'\hat{s}_{ab}}}{(z_\bullet-z_7)(z_7-z_5)(z_5-z_8)(z_8-z_6)(z_6-z_\bullet)}\,,
\end{equation}
with \emph{massless} five-point invariants $\hat{s}_{ab}$, which guarantees
${\rm SL}(2,\mathbb{R})$ invariance. The five independent invariants can be chosen as
\begin{equation}
    \hat{s}_{5\bullet}=s_{5\bullet}\,,\quad \hat{s}_{6\bullet}=s_{6\bullet}-s_{1234}\,,\quad \hat{s}_{56}=s_{56}\,,\quad \hat{s}_{57}=s_{57}\,,\quad \hat{s}_{67}=s_{67}\,.
\end{equation}
The massless invariants satisfy $\sum_{a}\hat{s}_{ab}=0$, while
$\sum_{a\in R\cup\{\bullet\}} s_{ab}=s_{1234}$ for $b\in R$ and
$\sum_{a\in R} s_{a\bullet}=2s_{1234}$. Solving,
\begin{equation}
\hat{s}_{58}=s_{58}-s_{1234}\,,\quad \hat{s}_{68}=s_{68}\,,\quad
\hat{s}_{7\bullet}=s_{7\bullet}-s_{1234}\,,\quad \hat{s}_{78}=s_{78}\,,\quad \hat{s}_{8\bullet}=s_{8\bullet}\,.
\end{equation}
Plugging these into \eqref{sl2rinv} with the gauge $z_\bullet=0$, $z_7=1$,
$z_8=\infty$ reproduces $\tilde{Z}_{R\cup\{\bullet\}}$. By ${\rm SL}(2,\mathbb{R})$
invariance we may instead fix $z_5=0$, $z_8=1$, $z_\bullet=\infty$, which gives
\begin{equation}
    \tilde{Z}_{R\cup\{\bullet\}}=\int_{0<z_6<z_7<1}dz_6\,dz_7\,\frac{|z_6|^{\alpha's_{56}}|z_7|^{\alpha's_{57}}|z_6-z_7|^{\alpha's_{67}}|z_6-1|^{\alpha's_{68}}|z_7-1|^{\alpha's_{78}}}{z_7(1-z_6)}\,,
\end{equation}
the expected integral for the simple node. It is finite, so we may set $\alpha'=0$:
\begin{equation}
    \left. \tilde{Z}_{R\cup\{\bullet\}}\right|_{\alpha'=0} =\int_{0<z_6<z_7<1}\frac{dz_6\,dz_7}{z_7(1-z_6)}=\zeta_2\,.
\end{equation}
Altogether, $Z_\id(\gamma)=\frac{\zeta_2}{\alpha'^3 s_{1234}}\big(\frac{1}{s_{12}s_{34}}+\cdots\big)+{\cal O}(\alpha'^{-2})$,
in agreement with \eqref{leadingpower} since $d_\gamma=2$ and $n-3-d_\gamma=3$.

\subsection{The general argument}

We now show that the argument holds for any internal edge of the SDT, so that it can be
applied recursively. An internal edge corresponds to a non-trivial  block of $\per$,
i.e.\ a set of labels $\{a_1,a_2,\ldots,a_m\}$ that is
consecutive in both $\gamma$ and the identity. A cyclic relabeling
allows us to consider, without loss of generality, an internal edge separating $L=\{1,2,\ldots,m\}$ from
$R=\{m+1,\ldots,n\}$, with propagator $1/\mathfrak{s}:= 1/s_{12\cdots m}$.
With the
gauge fixing $\{z_1,z_{n-1},z_n\}=\{0,1,\infty\}$, the change of variables
\eqref{crossratios} generalizes to
\begin{equation}
    z_a=\frac{u\,z_{m+1}\,x_a}{1-u+u\,x_a}\,,\qquad a\in\{2,3,\ldots,m-1\}\,,\qquad z_m=u\,z_{m+1}\,,
\end{equation}
with $0<x_2<x_3<\cdots<x_{m-1}<1$. The separation of the measure and Parke--Taylor
factor proceeds as before, where the combination $d\mu\,\pt\,{\rm FP}$ becomes the relevant one at $u=0$, while the Koba--Nielsen factor becomes
\begin{equation}
    {\rm KN}=u^{\alpha'\mathfrak{s}}\left(\prod_{a=m+2}^{n-2}z_{a}^{-\alpha'\mathfrak{s}}\right){\rm KN}_{L\cup\{\bullet\}}\,{\rm KN}_{R\cup\{\bullet\}}\,\big(1+{\cal O}(u)\big)\,.
\end{equation}
The $u$ integral again takes the form \eqref{uintegral} with $s_{1234}\to\mathfrak{s}$
and $\mathcal{G}(0)=Z_{L\cup\{\bullet\}}\,\tilde{Z}_{R\cup\{\bullet\}}$, where
$\tilde{Z}_{R\cup\{\bullet\}}$ contains the extra factor
$\prod_{a=m+2}^{n-2}z_{a}^{-\alpha'\mathfrak{s}}$. As before, we rewrite
$\tilde{Z}_{R\cup\{\bullet\}}$ as an ${\rm SL}(2,\mathbb{R})$-invariant integral over
$-\infty<z_\bullet<z_{m+1}<\cdots<z_{n}<\infty$ with massless invariants $\hat s_{ab}$.
There are $N=n-m+1$ labels, hence $N(N-3)/2$ independent invariants, which we choose as
\begin{equation}
\begin{aligned}
    &\hat{s}_{m+1,a}=s_{m+1,a}\,, && a\in\{\bullet,m+2,\ldots,n-1\}\,,\\
    &\hat{s}_{ab}=s_{ab}\,, && a,b\in\{m+2,\ldots,n-1\}\,,\\
    &\hat{s}_{a\bullet}=s_{a\bullet}-\mathfrak{s}\,, && a\in\{m+2,\ldots,n-2\}\,.
\end{aligned}
\end{equation}
Momentum conservation imposes $\sum_{a\neq b}\hat{s}_{ab}=0$ for every
$b\in R\cup\{\bullet\}$, together with the conditions
$\sum_{a\in R\cup\{\bullet\},\,a\neq b}s_{ab}=\mathfrak{s}$ for $b\in R$ and
$\sum_{a\in R}s_{a\bullet}=(n-m-2)\,\mathfrak{s}$. Solving for the remaining invariants gives
\begin{equation}
    \hat{s}_{m+1,n}=s_{m+1,n}-\mathfrak{s}\,,\qquad
    \hat{s}_{a\bullet}=s_{a\bullet}-\mathfrak{s}\ \ (a\in\{m+2,\ldots,n-1\})\,,
\end{equation}
while all other $\hat{s}_{ab}=s_{ab}$. Gauge fixing $z_{m+1}=0$, $z_n=1$ and
$z_\bullet=\infty$ in the invariant integral, the dependence on $\mathfrak{s}$ drops out
and $\tilde{Z}_{R\cup\{\bullet\}}=Z_{R\cup\{\bullet\}}$. Therefore
\be\label{factorization}
Z_\id(\gamma)\Big|_{\mathfrak{s}\to 0} = \frac{1}{\alpha'\mathfrak{s}}\,Z_{L\cup\{\bullet\}}\,Z_{R\cup\{\bullet\}}+\ldots,
\ee
where each factor is a $Z$-integral with integration domain and Parke--Taylor factor
given by the orderings induced by $\id$ and $\gamma$ on $L\cup\{\bullet\}$ and
$R\cup\{\bullet\}$.

\subsection{Decomposition of the leading power}\label{subsec:decomposition}

Iterating \eqref{factorization} along all internal edges of the SDT cuts the integral
into one $Z$-integral per internal node $v$ of $\SDT(\per)$. A node with $k_v$ children
gives a $(k_v+1)$-point $Z$-integral, $Z_\id(\gamma_v)$, whose $k_v+1$ legs are its
children, each a single label or a block, together with one leg for its parent edge
(or the trunk $n$, for the root). Here $\gamma_v$ is the ordering that $\gamma$ induces on
these legs, i.e.\ the pattern of the node followed by the parent leg. By \eqref{dZero} and
\eqref{finiteZ}:
\begin{itemize}
\item if $v$ is monotone, $\gamma_v$ equals the identity up to reflection, and
$Z_\id(\gamma_v)=\pm(\alpha')^{-(k_v-2)}m_v+\ldots$, where $m_v:= m(\id,\id)$ is the sum
over the $C_{k_v-1}$ complete bracketings of the children of $v$, each bracket that groups
consecutive children contributing the pole $1/s$ of the union of their labels;
\item if $v$ is simple, $Z_\id(\gamma_v)$ is finite, and its value at $\alpha'=0$ is a
non-vanishing cell-zeta value $\zeta_v$ of weight $k_v-2$.
\end{itemize}
We therefore arrive, up to an overall sign, at
\be\label{leadingSDT}
Z_\id(\gamma) =\frac{1}{(\alpha')^{n-3-d_\gamma}}
\prod_{e\,\in\, {\rm edges}}\frac{1}{s_e}\;
\prod_{v\ {\rm monotone}} m_v\;
\prod_{v\ {\rm simple}} \zeta_v
\;+\;{\cal O}\big((\alpha')^{-(n-4-d_\gamma)}\big)\,.
\ee
All kinematic invariants in \eqref{leadingSDT} are read off from the momenta flowing
through the edges of the SDT. For any vertex $v$ of the SDT (either an internal node or a leaf),
let $L(v)$ be the set of labels of the leaves below it, and let $P_v=\sum_{i\in L(v)}k_i$
be the momentum flowing through the edge above it. The first product runs over the edges
between internal nodes, i.e.\ over the non-trivial blocks of $\per$, and the edge
$e$ above a node $v$ contributes $1/s_e=1/P_v^2=1/s_{L(v)}$. For a monotone node $v$ with
children $v_1,\ldots,v_{k_v}$,
\be\label{mv}
m_v=\sum_{B}\ \prod_{b\in B}\frac{1}{s_{L(b)}}\,,\qquad
L(b)=\bigcup_{i\in b}L(v_i)\,,
\ee
where the sum runs over the $C_{k_v-1}$ complete bracketings $B$ of the sequence
$(v_1,\ldots,v_{k_v})$, and the product over the $k_v-2$ brackets $b\in B$ containing more than
one but not all of the children. In other words, $m_v$ is the $(k_v+1)$-point biadjoint
amplitude $m(\id,\id)$ with massive external momenta $P_{v_1},\ldots,P_{v_{k_v}}$ and
$-\sum_i P_{v_i}$. Finally, $\zeta_v$ is the cell-zeta value of the simple node $v$
defined above.

The power of $\alpha'$ in \eqref{leadingSDT} follows from counting. The maximal order of
the pole in $\alpha'$ is $n-3$, which occurs when the SDT has no simple nodes. Each simple
node $v$ removes $k_v-2$ powers of $1/\alpha'$ from this maximum, so the leading term has
a pole of order $n-3-d_\gamma$, with $d_\gamma=\sum_{v\,{\rm simple}}(k_v-2)$. The
transcendental weight of the leading coefficient is also
$\sum_{v\,{\rm simple}}(k_v-2)=d_\gamma$. Hence the leading term is a field-theory-like
rational function of the $s_{ij}$ multiplying a product of cell-zeta values of total
weight $d_\gamma$, consistent with the uniform transcendentality of the $\alpha'$
expansion of $Z$-integrals \cite{Broedel:2013aza,Broedel:2013tta,Schlotterer:2012ny}. For $d_\gamma=0$,
\eqref{leadingSDT} reduces to the CHY rule for $m(\id,\gamma)$ discussed in
section~\ref{subsec:CHY}.

\paragraph{Running examples.} For $\gamma_A=(\per_A,12)$ with $\per_A=11\,10\,2\,4\,1\,3\,6\,5\,9\,7\,8$,
see figure~\ref{fig:runningA}, the edges between internal nodes of the SDT are the
non-trivial  blocks of $\per_A$: $\{1,\ldots,9\}$ (with $s_{1\cdots 9}=s_{10,11,12}$),
$\{1,2,3,4\}$, $\{5,6\}$, $\{7,8,9\}$ and $\{7,8\}$, each giving a propagator. The two
monotone nodes of degree $3$ each contribute a sum over the two complete bracketings of
their children. For the $\dec$ root, $\per_A=\dec[1,1,\rho_A]$ with $\rho_A$ the block
carrying the values $\{1,\ldots,9\}$, the two bracketings are
\be
\dec[1,1,\rho_A]=21\big[21[1,1],\rho_A\big]=21\big[1,21[1,\rho_A]\big]\,.
\ee
The first groups the children $11$ and $10$, giving the pole $1/s_{10,11}$, and the second
groups $10$ with the block $\{1,\ldots,9\}$, giving $s_{1\cdots 10}=s_{11,12}$. For the
$\inc$ node, with children carrying the values $\{1,2,3,4\}$, $\{5,6\}$ and $\{7,8,9\}$,
the two bracketings group the first two or the last two children, giving $s_{1\cdots 6}$
and $s_{5\cdots 9}$. The monotone nodes of degree $2$ contribute $1$, and the simple node
$2413$, together with its parent internal edge, contributes the cell-zeta value
$Z_\id(2\,4\,1\,3\,5)|_{\alpha'=0}=\zeta_2$. Thus,
\be\label{runningresult}
Z_\id(\gamma_A)=\frac{\zeta_2}{\alpha'^{7}}\,
\frac{1}{s_{1234}\,s_{56}\,s_{789}\,s_{78}\,s_{10,11,12}}
\left(\frac{1}{s_{1\cdots 6}}+\frac{1}{s_{5\cdots 9}}\right)
\left(\frac{1}{s_{10,11}}+\frac{1}{s_{11,12}}\right)
+{\cal O}(\alpha'^{-6})\,,
\ee
in agreement with $n-3-d_{\gamma_A}=9-2=7$. 

For the second example, $\gamma_B=(\per_B,13)$ with $\per_B=10\,12\,2\,4\,1\,5\,3\,8\,6\,9\,7\,11$, see figure \ref{fig:runningB}, the edges between internal nodes are the
blocks $\{1,\ldots,9\}$ (with $s_{1\cdots 9}=s_{10,11,12,13}$), $\{1,\ldots,5\}$ and
$\{6,7,8,9\}$. The simple nodes $2413$ and $3142$ each contribute $\zeta_2$, the simple
node $24153$ contributes the six-point cell-zeta value $2\zeta_3$, and the $\inc$ node of
degree $2$ contributes $1$, so
\be\label{running2result}
Z_\id(\gamma_B)=-\frac{2\,\zeta_2^2\,\zeta_3}{\alpha'^{3}}\,
\frac{1}{s_{1\cdots 5}\,s_{6789}\,s_{10,11,12,13}}+{\cal O}(\alpha'^{-2})\,,
\ee
with weight $d_{\gamma_B}=7$ and $n-3-d_{\gamma_B}=3$ poles.

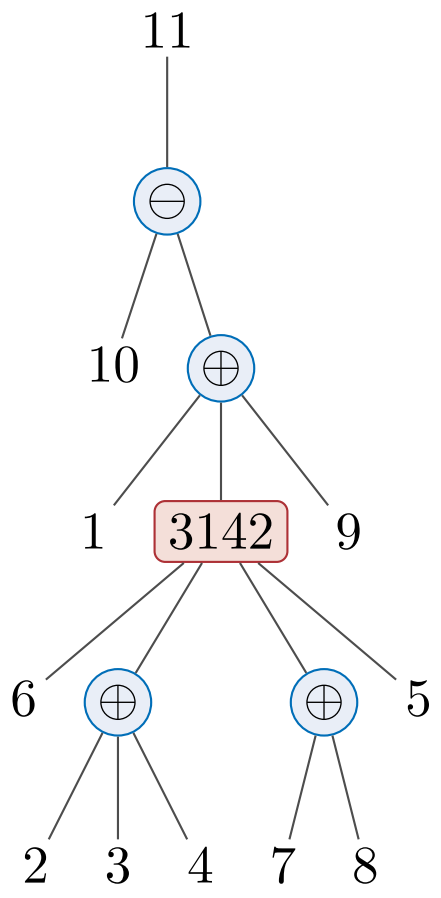
\begin{figure}[t]
\centering
\begin{forest} sdt
[$11$
  [$\dec$, mono
    [$10$]
    [$\inc$, mono
      [$1$]
      [$3142$, simple
        [$6$]
        [$\inc$, mono [$2$] [$3$] [$4$]]
        [$\inc$, mono [$7$] [$8$]]
        [$5$]]
      [$9$]]]]
\end{forest}
\caption{The SDT of $\gamma_C=(\per_C,11)$, with $\per_C=10\,1\,6\,2\,3\,4\,7\,8\,5\,9$,
the $n=11$ example of \cite{Mafra:2016mcc} after relabelling. The trunk $11$ is drawn on top
and the leaves carry the original labels; reading them from left to right gives $\per_C$.
The only simple node is $3142$, of degree $4$, so $d_{\gamma_C}=2$. Unlike in
$\gamma_A$, two of its children are monotone nodes.}
\label{fig:runningC}
\end{figure}

\paragraph{Extra example from the literature.} Here we also show the $n=11$ example
of equation (3.9) of \cite{Mafra:2016mcc}, which has some similarities to our running
example $\gamma_A$. The authors of \cite{Mafra:2016mcc} compute the integral with integration domain
$1\,3\,4\,5\,8\,2\,6\,7\,9\,11\,10$ and Parke-Taylor factor given by the identity.
Relabelling the particles so that the integration domain becomes the identity, this is
$Z_\id(\gamma_C)$ with $\gamma_C=(\per_C,11)$ and
\be
\per_C=10\;1\;6\;2\;3\;4\;7\;8\;5\;9
=\dec\Big[1,\ \inc\big[1,\ 3142\big[1,\inc[1,1,1],\inc[1,1],1\big],\ 1\big]\Big]\,.
\ee
As for $\gamma_A$, there is a single simple node, of degree $4$, so $d_{\gamma_C}=2$ and
the leading term has $n-3-d_{\gamma_C}=6$ poles. Unlike in $\gamma_A$, however, the simple
node is not at the bottom of the tree: two of its children are themselves monotone nodes,
see figure~\ref{fig:runningC}. The edges between internal nodes are the strong blocks
$\{1,\ldots,9\}$ (with $s_{1\cdots 9}=s_{10,11}$), $\{2,\ldots,8\}$ (with
$s_{2\cdots 8}=s_{1,9,10,11}$), $\{2,3,4\}$ and $\{7,8\}$. The $\dec$ root has degree $2$ and
contributes $1$. The $\inc$ node with children $1$, $\{2,\ldots,8\}$ and $9$ gives
$1/s_{1\cdots 8}+1/s_{2\cdots 9}=1/s_{9,10,11}+1/s_{1,10,11}$, the node $\inc[2,3,4]$ gives
$1/s_{23}+1/s_{34}$, and the simple node $3142$ contributes $\zeta_2$. Thus
\be\label{runningCresult}
Z_\id(\gamma_C)=-\frac{\zeta_2}{\alpha'^{6}}\,
\frac{1}{s_{1,9,10,11}\,s_{10,11}\,s_{234}\,s_{78}}
\left(\frac{1}{s_{23}}+\frac{1}{s_{34}}\right)
\left(\frac{1}{s_{1,10,11}}+\frac{1}{s_{9,10,11}}\right)
+{\cal O}(\alpha'^{-5})\,,
\ee
in agreement with equation (3.9) of \cite{Mafra:2016mcc} after undoing the relabelling, under which the blocks $\{2,3,4\}$ and $\{7,8\}$ become
$\{3,4,5\}$ and $\{6,7\}$ while the other blocks keep their labels,
and after accounting for their normalization, which includes an extra factor of
$(\alpha')^{n-3}$.

\subsection{Finite Z-integrals}\label{subsec:finite}

Finally we turn to the nodes themselves: the finite $Z$-integrals \eqref{finiteZ}, for
which $\per$ is simple and the leading term has the maximal
transcendental weight $n-3$. The overall signs depend on the Parke--Taylor orientation
convention; the physical content is the relative combination of transcendentals.

There is an additional symmetry. Relabelling all the entries by an element $g\in D_n$ maps
$D_\id$ to itself (up to orientation) and $\gamma$ to $g\circ\gamma$, while the
integrand of \eqref{finiteZ} is independent of the kinematics. Hence $Z_\id(\gamma)$ at
$\alpha'=0$ is constant, up to sign, on orbits of the dihedral action on labels, in addition to the
dihedral action on positions that we already quotient by. 
The $s_{n-1}/2$ simple orderings fall into
\be\label{classes}
1,\ 1,\ 5,\ 17,\ 105 \qquad\text{classes for}\qquad n=5,6,7,8,9\,.
\ee
These integrals and their classes have appeared before in the mathematics literature.
In \cite{brown2014zetavalues}, Brown studied cellular integrals on $\mathcal{M}_{0,n}$ as a
geometric framework for irrationality proofs of zeta values, recovering in particular
Ap\'ery's approximations to $\zeta_2$ and $\zeta_3$ from the cases $n=5$ and $n=6$. The
convergence condition for these integrals, that no set of $2\le k\le n-2$ consecutive
labels be consecutive in both dihedral structures, is precisely the condition that the
corresponding permutation be simple; for $n\le 7$ it reduces to the classical dinner-table
problem. The numbers of convergent configurations up to dihedral symmetry computed in
\cite{brown2014zetavalues} agree with \eqref{classes}. The integrals at $\alpha'=0$ are the values tabulated there for $n\le 8$,
which we reproduce in table~\ref{tab:finite} for the reader's convenience, organized by
classes of simple permutations. Throughout, $\zeta_2=\pi^2/6$ and $\zeta_4=\pi^4/90$, with $\zeta_2^2=\tfrac52\,\zeta_4$.

\begin{table}[t]
\centering
\begin{subtable}[t]{\textwidth}\centering
\begin{tabular}{@{}c c @{\qquad} c c@{}}
\toprule
$\gamma$ & $Z_\id(\gamma)|_{\alpha'=0}$ & $\gamma$ & $Z_\id(\gamma)|_{\alpha'=0}$ \\
\midrule
$2\,4\,1\,3\,5$ & $\zt$ & $2\,4\,6\,1\,3\,5\,7$ & $\tfrac{27}{4}\,\zf$ \\[0.5ex]
$4\,1\,3\,5\,2\,6$ & $2\,\zth$ & $5\,1\,3\,6\,2\,4\,7$ & $\tfrac{5}{2}\,\zf$ \\[0.5ex]
$4\,6\,1\,3\,5\,2\,7$ & $\tfrac{17}{4}\,\zf$ & $4\,1\,3\,6\,2\,5\,7$ & $\tfrac{7}{4}\,\zf$ \\[0.5ex]
 & & $3\,6\,2\,5\,1\,4\,7$ & $\tfrac{3}{4}\,\zf$ \\
\bottomrule
\end{tabular}
\caption{$n=5,6,7$.}
\end{subtable}

\vspace{2ex}
\begin{subtable}[t]{\textwidth}\centering
\begin{tabular}{@{}c c @{\qquad} c c@{}}
\toprule
$\gamma$ & $Z_\id(\gamma)|_{\alpha'=0}$ & $\gamma$ & $Z_\id(\gamma)|_{\alpha'=0}$ \\
\midrule
$4\,7\,1\,3\,5\,2\,6\,8$ & $2\,\zt\zth$ & $5\,7\,4\,1\,3\,6\,2\,8$ & $2\,\zt\zth$ \\
$6\,1\,3\,5\,2\,7\,4\,8$ & $\zfi+\zt\zth$ & $2\,7\,5\,1\,3\,6\,4\,8$ & $9\,\zfi-2\,\zt\zth$ \\
$6\,4\,7\,1\,3\,5\,2\,8$ & $2\,\zfi+4\,\zt\zth$ & $4\,2\,7\,5\,1\,3\,6\,8$ & $-7\,\zfi+6\,\zt\zth$ \\
$6\,1\,3\,5\,7\,2\,4\,8$ & $\zfi+3\,\zt\zth$ & $4\,7\,2\,5\,1\,3\,6\,8$ & $-8\,\zfi+5\,\zt\zth$ \\
$2\,7\,4\,6\,1\,3\,5\,8$ & $9\,\zfi-2\,\zt\zth$ & $5\,2\,7\,4\,1\,3\,6\,8$ & $8\,\zfi-3\,\zt\zth$ \\
$4\,7\,2\,6\,1\,3\,5\,8$ & $9\,\zfi-4\,\zt\zth$ & $5\,1\,3\,7\,2\,6\,4\,8$ & $9\,\zfi-4\,\zt\zth$ \\
$5\,1\,3\,6\,2\,7\,4\,8$ & $-\zfi+\zt\zth$ & $3\,6\,1\,4\,7\,2\,5\,8$ & $16\,\zfi-8\,\zt\zth$ \\
$4\,1\,3\,6\,2\,7\,5\,8$ & $2\,\zfi$ & $5\,1\,4\,7\,2\,6\,3\,8$ & $-7\,\zfi+4\,\zt\zth$ \\
$4\,7\,5\,1\,3\,6\,2\,8$ & $\zfi+\zt\zth$ & & \\
\bottomrule
\end{tabular}
\caption{$n=8$.}
\end{subtable}
\caption{Finite $Z$-integrals for $n\leq 8$, one representative per dihedral class of simple orderings.}
\label{tab:finite}
\end{table}

For $n=5$ and $n=6$ the MZV spaces of weight $2$ and $3$ are one-dimensional, spanned by
$\zt$ and $\zth$, and there is a single class. For $n=7$ the weight-4 space is
one-dimensional, spanned by $\zf$, so every value is a rational multiple of $\pi^4$;
there are five classes. 

For $n=8$ the weight-5 space is two-dimensional for the first time, spanned by $\zfi$
and $\zt\zth$. Each of the seventeen classes gives an \emph{integer} combination of the
two, and the seventeen classes yield thirteen distinct values, and both independent
transcendentals are realized. All values in table~\ref{tab:finite} are positive,
consistent with the integrand of \eqref{finiteZ} having a definite sign on $D_\id$.

The appearance of both $\zfi$ and $\zt\zth$ is an instance of a general fact. In the frame $\{z_{n-2},z_{n-1},z_n\}=\{1,\infty,0\}$ every form $\prod_i dz_i/(z_i-a_i)$ with $a_i\in\{0,1\}$ is a
$\mathbb{Q}$-linear combination of Parke--Taylor forms. Integrating over $D_\id$, every
convergent iterated integral on $0<z_1<\cdots<z_{n-3}<1$, and hence every multiple zeta
value of weight $n-3$, arises as the $\alpha'\to0$ limit of a convergent linear combination
of $Z$-integrals $Z_\id(\gamma)$. This is the physics counterpart of the statement that the
algebra of cell-zeta values coincides with the algebra of multiple zeta values
\cite{Brown:2009qja,Brown_2010}. The individual $Z_\id(\gamma)$ in such a combination are not finite in general, only those with $\gamma=(\per,n)$ and $\per$ simple are. Whether the finite
$Z$-integrals alone span the space of multiple zeta values of weight $n-3$ is a stronger
question. Table~\ref{tab:finite} shows that this is the case for $n\le 8$: they span the
one-dimensional spaces of weight $2$, $3$ and $4$, and the two-dimensional space of weight
$5$.

\section{Distance from the Identity: Tree-based Definition, 
and Distribution}\label{sec:distance}

The distance \eqref{distanceSDT} admits a definition in terms of trees which explains
its name. Tree-level cubic Feynman diagrams with $n$ external particles, endowed with
internal edge lengths (Schwinger parameters), form the Billera--Holmes--Vogtmann space
${\rm BHV}_{n-1}$ \cite{Billera:2001}. It is made of $(2n-5)!!$ orthants
$\mathbb{R}^{n-3}_{\ge 0}$, one per cubic tree, with coordinates given by the lengths of
the $n-3$ internal edges. Two orthants are glued when the corresponding trees agree
after setting one internal edge length to zero, and all orthants share the origin, which
corresponds to the star tree. Note that setting an edge length to zero gives the same result as contracting the edge in the graph theory sense; both ways of thinking of it are useful.  For each ordering $\alpha$ we denote by $\cT(\alpha)$ the
union of the $C_{n-2}$ orthants of trees planar with respect to $\alpha$. Every cubic
tree is planar with respect to $2^{n-3}$ orderings.

\begin{defn}\label{def:treedistance}
Given an ordering $\gamma$, the \emph{tree distance} $d_\gamma$ is the smallest
number so that there is some cubic tree for which contracting that many internal edges results in a tree belonging to
both $\cT(\id)$ and $\cT(\gamma)$.
\end{defn}

Equivalently, $n-3-d_\gamma$ is the dimension of the largest cone in
$\cT(\id)\cap\cT(\gamma)$, i.e.\ the maximal number of compatible poles shared by both
orderings. The star tree belongs to all $\cT(\gamma)$, so $d_\gamma\le n-3$.
Definition~\ref{def:treedistance} is intuitive but computationally expensive, while
definition~\ref{def:distance} can be computed in linear time. They agree:

\begin{thm}\label{thm:equivalence}
For every ordering $\gamma=(\per,n)$, $\displaystyle d_\gamma=\!\!\!\sum_{v\,\in\,\SDT(\per),\,  {\rm simple}}\!\!\!\!\!\!\!\!\!\!\!\!(k_v-2)$.
\end{thm}

From the physics point of view, 
theorem \ref{thm:equivalence} can be understood from the discussion of the Z-integrals in the previous section, i.e., the leading term \eqref{leadingSDT} has $n-3-d_\gamma$ poles in each
term, and these are maximal sets of compatible shared poles.

To prove the theorem, we first use the following graph-theoretic notions. Given a tree $T$ and a vertex $v$ of
degree $\ge4$, an \emph{expansion} of $T$ at $v$ is a tree $T'$ with the same
leaves together with a connected cubic subtree $T''\subset T'$ such that
$T'/T''=T$ and where the vertex $v$ is the contraction of $T''$. A \emph{total expansion} of $T$ is
obtained by expanding at every vertex. Given a cubic tree and a subset of its labels,
the \emph{induced} cubic tree is obtained by removing all other leaves and
contracting internal edges until the tree is cubic; it is independent of the order of
contractions. Given an internal edge $e$ of a tree $T$, deleting it gives two trees $T_{1}^e$
and $T_2^e$. An internal edge $e$ of a tree $T$ planar with respect to $\gamma$ is
\emph{necessary} if every contraction of $T$ that is planar with respect to the
identity contracts $e$. Throughout, the reference ordering is $\id=(1,2,\ldots,n)$ and we
write $D=\sum_{v\ {\rm simple}}(k_v-2)$, the sum running over simple nodes of
$\SDT(\per)$.

\begin{proof}
\emph{Upper bound, $d_\gamma\le D$.} Construct the $\SDT$ of $\gamma$, that is the tree obtained by attaching
a leaf labelled $n$ (the trunk) to the root of $\SDT(\per)$, with leaves labelled
by the original labels, and let $T$ be any total expansion of it. Then $T$ is a cubic
tree planar with respect to $\gamma$. Contract all the internal edges produced by expanding the
simple nodes, and call the result $T'$; there are exactly $D$ edges contracted, since a node of
degree $k_v$, with $k_v+1$ neighbors, expands into $k_v-2$ internal edges. It remains to
show that $T'$ is planar with respect to the identity. For every simple node, all of its
children are now attached to a single vertex, so we may permute them into the
increasing order; for every expanded $\dec$ node we reflect the corresponding subtree.
Expanded $\inc$ nodes are already in the correct order. The resulting planar embedding
of $T'$ shows that it is planar with respect to $\id$.

\emph{Lower bound, $d_\gamma\ge D$.} We show that every cubic tree $T$ planar with
respect to $\gamma$ has at least $D$ necessary edges.

\emph{Claim.} Let $\omega$ be a simple node of $\SDT(\per)$ all of whose
children are leaves, labelled $\omega_1,\ldots,\omega_k$ in order, and set $\omega_0=n$.
If an internal edge $e$ of $T$ is such that $T_1^e$ and $T_2^e$ each contain at least two
of the labels $\omega_0,\omega_1,\ldots,\omega_k$, then $e$ is necessary.

\emph{Proof of claim.} Suppose $e$ is not necessary. Contracting all internal edges of
$T$ except $e$ gives a tree with a single internal edge whose two sides are the leaf
sets of $T_1^e$ and $T_2^e$. Since some contraction of $T$ keeping $e$ is planar with
respect to $\id$, so is this tree; it is also planar with respect to $\gamma$. Hence the
leaf set $X$ of the side not containing $n$ is consecutive in both orderings, i.e.\ it is
a block of $\per$. The block $B=\{\omega_1,\ldots,\omega_k\}$ of $\omega$ is also a
block of $\per$, and so is $X\cap B$. By assumption $X$ contains at least two of the
$\omega_i$ with $i\ge1$, and the other side contains $n$ and at least one $\omega_i$.
Therefore $X\cap B$ is a non-trivial block of $\omega$, contradicting its simplicity.

We now prove the bound by induction on the number of internal nodes of
$\SDT(\per)$. If there is a single node and it is monotone, $D=0$ and there is
nothing to prove. If it is simple, then $k=n-1$, each $\omega_i$ is a single leaf, and
every internal edge of the cubic tree $T$ has at least two leaves on each side, so by the
claim all $n-3=D$ internal edges are necessary.

For the inductive step, choose an internal node $\omega$ all of whose children are
leaves, labelled $\omega_1,\ldots,\omega_k$ in order. Let $T'$ be the cubic tree induced
on all labels of $T$ except $\omega_2,\ldots,\omega_k$. Then $T'$ is planar with respect
to an ordering $\gamma'$ whose SDT is that of $\gamma$ with $\omega$ replaced by a leaf labelled with $\omega_1$,
and the inductive hypothesis applies to it. Notice that this new permutation is just the deflation of $\gamma$ with respect to $\omega$. If $\omega$ is monotone we are done. If
$\omega$ is simple, we need to find $k-2$ further necessary edges among those
contracted in passing from $T$ to $T'$. Since $k-1$ edges are contracted, we look for a
set $A$ of edges with $T'=T/A$ (after removing the leaves $\omega_2,\ldots,\omega_k$)
such that all but one edge of $E$ is necessary.

Let $W$ be the walk in $T$ given by the union of the unique paths
$\omega_i\to\omega_{i+1}$ for $i=1,\ldots,k-1$, and let $v$ be the last vertex of the
shortest path from the leaf $n$ to $W$. Now let $E$ be the walk given by the paths $v \to \omega_2 \to \omega_3 \to \cdots \to \omega_k$. We show that every edge $e \in E$ is necessary. We have a few cases, depending on $W$ and $E$:

\emph{Case 1:} $e$ appears once in $E$ and $W$.\\
Here, one of the sides of $e$ contains $n$ and $\omega_1$, and its other side contains $\omega_{k-1}$ and $\omega_k$, so by the claim it is necessary.

\emph{Case 2:} $e$ appears twice in $E$, but once in $W$.\\
In this case $E$ traverses the edge twice, but it is only traversed once by $W$, so $E$ backtracks along $e$, beginning and ending on the same side of it. Thus one of the sides of $e$ contains $\omega_1$ and $\omega_2$, and its other side contains $n$ and $\omega_k$, so by the claim it is necessary.

\emph{Case 3:} $e$ appears twice in $E$ and $W$.\\
In this case, $W$ contains an edge traversed twice in a row.
Since $\omega_1,\ldots,\omega_k$ are cyclically ordered in $T$, one side of this edge is a
cherry, so one side of $e$ contains this cherry, while the other side contains at least
$\omega_1$ and $\omega_k$. Again $e$ is necessary by the claim.

Now since $E$ contains at least the vertex $v$ and the vertices adjacent to $\omega_2, \ldots , \omega_{k-1}$, it contains at least $k-1$ vertices, and thus must contain at least $k-2$ edges. Thus, we can choose $k-2$ edges $E'$ in $E$ each incident to one of $\omega_2, \ldots , \omega_{k-1}$. Contracting $E'$ and removing legs $\omega_2, \ldots , \omega_{k-1}$ gives a tree in which each vertex has degree $\leq 3$, and thus we can find a set $E' \cup \{e\}$ such that $T' = T / (E' \cup \{e\})$, as required. By induction the proof is complete.
\end{proof}

\subsection{Generating function for $\cN_{n,d}$}\label{subsec:GF}

Let $\cN_{n,d}$ be the number of orderings of $n$ elements at distance $d$ from the
identity. A direct computation is expensive, but theorem~\ref{thm:equivalence} reduces
it to counting SDTs. This problem is well suited to a generating function argument as it is a problem of counting rooted trees with certain constraints on which internal vertices can have which kinds of children.  Our argument is at its core the same as that of Albert, Atkinson and Klazar
\cite{Albert:2003}, who related the generating functions of permutations,
$F(x)=\sum_{k\ge1}k!\,x^k$, and of simple permutations, $S(x)=\sum_{k\ge4}s_kx^k$, by
\be\label{AAK}
S(F(x))=F(x)\,\frac{1-F(x)}{1+F(x)} - x\,,
\ee
though refined in our case to keep track of the distance and the number of monotone vertices.

Since placing $n$ at the end fixes the cyclic symmetry, $\cN_{n,d}$ is half the number of
SDTs with $m := n-1$ leaves and $\sum_{v\,{\rm simple}}(k_v-2)=d$. These are rooted
plane trees with three kinds of internal nodes: simple nodes of degree $k\ge4$ (of which there are
$s_k$ for each $k$), and $\inc$ and $\dec$ nodes of degree $k\ge2$, such that no
$\inc$ node has an $\inc$ child and no $\dec$ node has a $\dec$ child. Let
$T(x,t,u)$ be their generating function, where $x$ counts leaves, $u$ counts the
distance (a simple node of degree $k$ has weight $u^{k-2}$) and, as an additional
refinement, $t$ assigns weight $t^{k-1}$ to a monotone node of degree $k$. Let $T_s$,
$T_\inc$, $T_\dec$ be the generating functions of trees whose root is simple,
increasing, or decreasing, respectively. Then
\begin{align}
  T &= x + T_s + T_\inc + T_\dec\,, &
  T_s &= \sum_{k\ge4}s_k\,u^{k-2}\,T^k\,, \nn\\
  T_\inc &= \sum_{k\ge2}t^{k-1}(T-T_\inc)^k\,, &
  T_\dec &= \sum_{k\ge2}t^{k-1}(T-T_\dec)^k\,.
\end{align}
By symmetry $T_\inc=T_\dec$ so write $T_a:=T_\inc=T_\dec$.  Then summing the geometric series gives
$T_a=t(T-T_a)^2/(1-tT+tT_a)$ which rearranges to $T_a=tT^2/(1+tT)$. Hence
\be
T = x + \frac{2tT^2}{1+tT}+\sum_{k\ge4}s_ku^{k-2}T^k.
\ee
Multiplying by the denominator and rearranging we obtain
\be
T = x\,\Phi(T,t,u)\,,
\ee
where
\be\label{Phi}
\Phi(z,t,u) = \frac{1+tz}{1-tz-(1+tz)\sum_{k\geq 4}s_k\,u^{k-2}z^{k-1}}\,.
\ee
This is perfectly arranged for the Lagrange inversion formula,
$[x^m]T=\frac{1}{m}[z^{m-1}]\Phi(z,t,u)^m$. Setting $t=1$,
\be\label{Nnd}
\cN_{n,d} = \frac{1}{2(n-1)}\,\big[ z^{n-2}u^{d}\big]\, \Phi(z,1,u)^{n-1}\,.
\ee

At $u=1$, \eqref{Nnd} reduces to the Lagrange inversion of \eqref{AAK} and
$\sum_{d=0}^{n-3}\cN_{n,d}=(n-1)!/2$. Since $s_3=0$, $\cN_{n,1}=0$ for all $n$ (see table \ref{tab:Nnd}).

The coefficient extraction can be done explicitly. For convenience write $\cN_{n,d}(t)$ for $\frac{1}{2}[x^mu^d]T$, so $\cN_{n,d} = \cN_{n,d}(1)$.
By the negative binomial theorem, we get the $u$ extraction from $\Phi^m$
\begin{align*}
  [u^d]\Phi(z,t,u)^m 
  & = \left(\frac{1+tz}{1-tz}\right)^m [u^d] \sum_{\ell\geq 0}\binom{m+\ell-1}{\ell}\left(\frac{1+tz}{1-tz}\right)^\ell \left( \sum_{j\geq 2}s_{j+2}u^{j}z^{j+1}\right)^\ell \\
    & = \sum_c \left(\frac{1+tz}{1-tz}\right)^{m+r(c)}z^{d+r(c)} \binom{m+r(c)-1}{r(c)}\prod_{i=1}^\ell s_{c_i+2}
\end{align*}
where we write $\sum_c$ as an abbreviation for the sum over the compositions of $d$ with parts at least 2 and write $r(c)$ for the number of parts.
Therefore
\begin{align*}
  [z^{m-1}u^d]\Phi(z,u)^m & =  \sum_c  \binom{m+r(c)-1}{r(c)}\left(\prod_{i=1}^\ell s_{c_i+2}\right)[z^{m-1}]\left(\frac{1+tz}{1-tz}\right)^{m+r(c)}z^{d+r(c)} \\
  & = \sum_c  \binom{m+r(c)-1}{r(c)}\left(\prod_{i=1}^\ell s_{c_i+2}\right) H(m+r(c), q(c))t^{q(c)}
\end{align*}
where $q(c) = m-1-d-r(c)$ and
\be
H(q,p)=[z^q]\left(\frac{1+z}{1-z}\right)^p=\sum_{\ell=0}^{q}\binom{p}{\ell}\binom{p+q-\ell-1}{q-\ell}\,.
\ee
It remains only to collect together the terms corresponding to compositions which give the same partition upon forgetting the order of the parts.  Letting $\lambda$ be the partition with $a_2$ parts of size $2$, $a_3$ parts of size $3$ and so on, we see there are $r(\lambda)!/\prod_{j\geq 2}a_j!$
compositions which become $\lambda$ upon forgetting the order of the parts.  Thus
\be\label{Nexplicit}
\cN_{n,d}(t)=\!\!\sum_{\substack{\lambda\vdash d\\ \text{parts}\,\ge2}}\!\!
t^{\,q(\lambda)}\;\frac{m(m+1)\cdots(m+r(\lambda)-1)}{2m\,\prod_{j\geq 2}a_j!}
\Big(\prod_{j\geq 2}s_{j+2}^{\,a_j}\Big)\,H\big(m+r(\lambda), q(\lambda)\big).
\ee
Each partition $\lambda$ corresponds to SDTs with $a_i$ simple nodes of degree
$\lambda_i+2$ for each $i\geq 2$, and $t^{q(\lambda)}$ records that their monotone nodes have
$\sum(k_v-1)=q(\lambda)$. 
Setting $t=1$ recovers $\cN_{n,d}$. We have checked
\eqref{Nnd} and \eqref{Nexplicit} against a brute-force computation of $d_\gamma$ for
all orderings with $n\le 9$. The first values are given in table~\ref{tab:Nnd}; for
instance, the running example $\gamma_A$ is one of $\cN_{12,2}=1\,022\,760$
orderings of twelve points at distance two. Codes implementing \eqref{Nnd} and \eqref{Nexplicit} are given in
appendix~\ref{app:mathematica}.

\begin{table}[t]
\centering
\begin{tabular}{@{}c|rrrrrrrr@{}}
\toprule
$n\backslash d$ & 0 & 1 & 2 & 3 & 4 & 5 & 6 & 7 \\
\midrule
4  & 3 & 0 & & & & & & \\
5  & 11 & 0 & 1 & & & & & \\
6  & 45 & 0 & 12 & 3 & & & & \\
7  & 197 & 0 & 98 & 42 & 23 & & & \\
8  & 903 & 0 & 688 & 384 & 376 & 169 & & \\
9  & 4279 & 0 & 4482 & 2934 & 3906 & 3096 & 1463 & \\
10 & 20793 & 0 & 28004 & 20400 & 33240 & 35120 & 29810 & 14073 \\
\bottomrule
\end{tabular}
\caption{Number $\cN_{n,d}$ of orderings of $n$ points at distance $d$ from the identity.
The column $d=1$ vanishes identically, since there are no simple permutations of length $3$
($s_3=0$), so a single simple node always contributes at least $2$ to the distance. The
first column gives the little Schr\"oder numbers $S_{n-1}$, the last entry of each row is
$s_{n-1}/2$, and each row sums to $(n-1)!/2$.}
\label{tab:Nnd}
\end{table}

\subsection{Distribution of the distance}\label{subsec:distribution}

\begin{figure}[t]
    \centering
\includegraphics[width=0.8\linewidth]{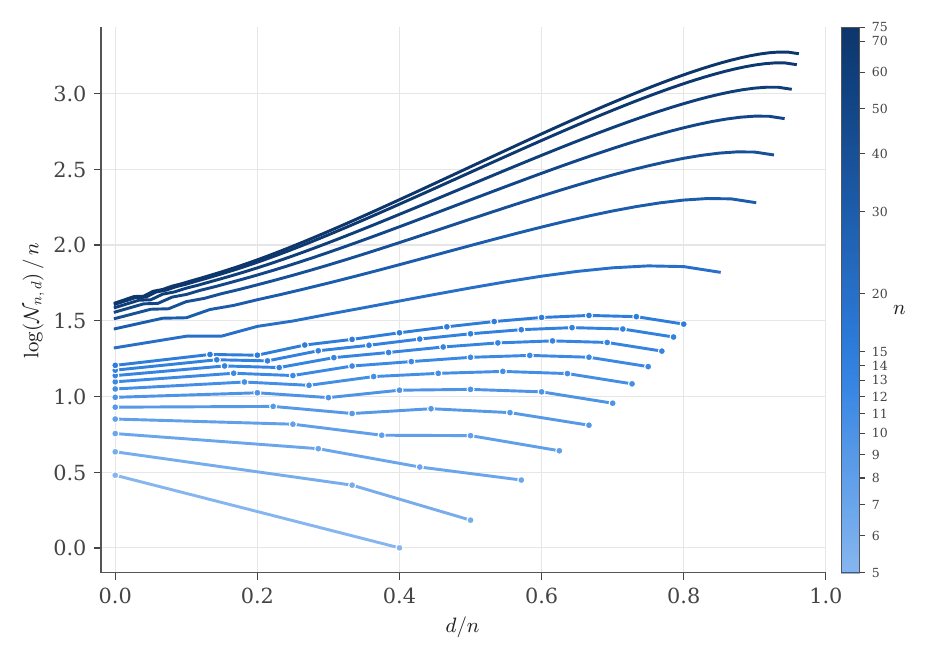}
	\caption{$\log(\cN_{n,d})/n$ against $d/n$ for $n\in\{5,6,\ldots,15,20,30,40,50,60,70,75\}$, where the data points are joined by lines
  for clarity (points are shown for $n\leq 15$). The change of sign of the ``slope'' occurs at $n\sim 11$.}
	\label{transition}
\end{figure}

Here we consider the random variable representing the distance of an ordering of $n$ labels from the identity. Clearly, the corresponding probability function is given by $f(n,d)=2\cN_{n,d}/(n-1)!$. This function exhibits an interesting
change of behavior around $n\sim 11$, where for smaller $n$ the distribution is dominated by orderings close to the identity, while for
larger $n$ it is dominated by orderings far from it, as shown in figure~\ref{transition}.
This change of regime at a finite value of $n$ is reminiscent of the behavior
found in \cite{Cachazo:2021llu, Cachazo:2026dzw} in a related context. 

Because of the rapid growth of $\cN_{n,d}$ with $n$, we plot the
entropy-like quantity $\frac1n\log\cN_{n,d}$ against $d/n$. For small $n$, $\cN_{n,d}$
is largest at relatively small values of $d$, whereas for large $n$ the orderings
concentrate at large $d$. For $20\leq n\leq 75$, a fit of $f(n,d)$ shows that it is well described by a
Beta-Binomial distribution with $n-3$ trials,
\begin{equation}\label{betabinom}
f(n,d)\simeq\binom{n-3}{d}\frac{{\rm B}(d+a(n),\,n-3-d+b(n))}{{\rm B}(a(n),\,b(n))}\,,
~~
a(n)\simeq\frac{1}{4}\,n^2 +a_1\,n+a_0\,, ~~ b(n)\simeq\frac{1}{2}\,n+b_0\,,
\end{equation}
where ${\rm B}(x,y)=\Gamma(x)\Gamma(y)/\Gamma(x+y)$, and the fit gives $a_1\simeq-10/3$,
$a_0\simeq10$ and $b_0\simeq-3$.
These values depend mildly on the fitting procedure and on
the range of $n$, and should be regarded as effective; with them, the total variation
distance is below $1.1\%$ for all
$20\le n\le 75$, and decreases with $n$.

As a consistency check, the asymptotics of the endpoints $\cN_{n,n-3}$ and $\cN_{n,0}$ are
known. First, $\cN_{n,n-3}=s_{n-1}/2$, and \eqref{simplecount} gives
$f(n,n-3)=e^{-2}\big(1-\frac{4}{n}+{\cal O}(n^{-2})\big)$, while \eqref{betabinom} gives
$f(n,n-3)=e^{-2}\big(1-\frac{4}{n}(b_0-2a_1-3)+{\cal O}(n^{-2})\big)$. The leading term
matches, and at subleading order one would need $b_0-2a_1-3=1$, while the fit gives
$2/3$. Second, $\cN_{n,0}=S_{n-1}$, and since
$S_m\sim (3+2\sqrt2)^m m^{-3/2}$ one has
$\log f(n,0)=-n\log n+2.76\,n+{\cal O}(\log n)$, while \eqref{betabinom} gives
$-n\log n+1.34\,n+{\cal O}(\log n)$. Both endpoints are thus matched at leading order,
with the subleading discrepancies reflecting that the fit is dominated by the bulk of
the distribution.

\section{The Planar Packing Problem}\label{sec:packing}

Scattering amplitudes in the biadjoint scalar theory play a crucial role in the Kawai-Lewellen-Tye (KLT) formula that connects graviton amplitudes to gluon amplitudes \cite{Kawai:1985xq}. The formula expresses graviton amplitudes as a linear combination of products of gluon amplitudes sewn together by submatrices of the matrix of biadjoint amplitudes $m(\alpha,\beta)$. Finding non-singular diagonal submatrices of $m(\alpha,\beta)$ simplifies parts of the KLT formula. Finding the largest sets of orderings that give rise to such diagonal matrices is the main physical motivation for this section.

From a mathematical perspective, recall from section \ref{sec:distance}, that for a given ordering $\alpha$, ${\cal T}(\alpha)\subset {\rm BHV}_{n-1}$ is the set of trees planar with respect to the ordering $\alpha$. Moreover, ${\cal T}(\alpha)$ is a connected set in ${\rm BHV}_{n-1}$. In this sense, the question we explore in this section is that of finding the largest number of  ${\cal T}(\alpha)$ which do not pairwise intersect in ${\rm BHV}_{n-1}$.

\subsection{Definition}

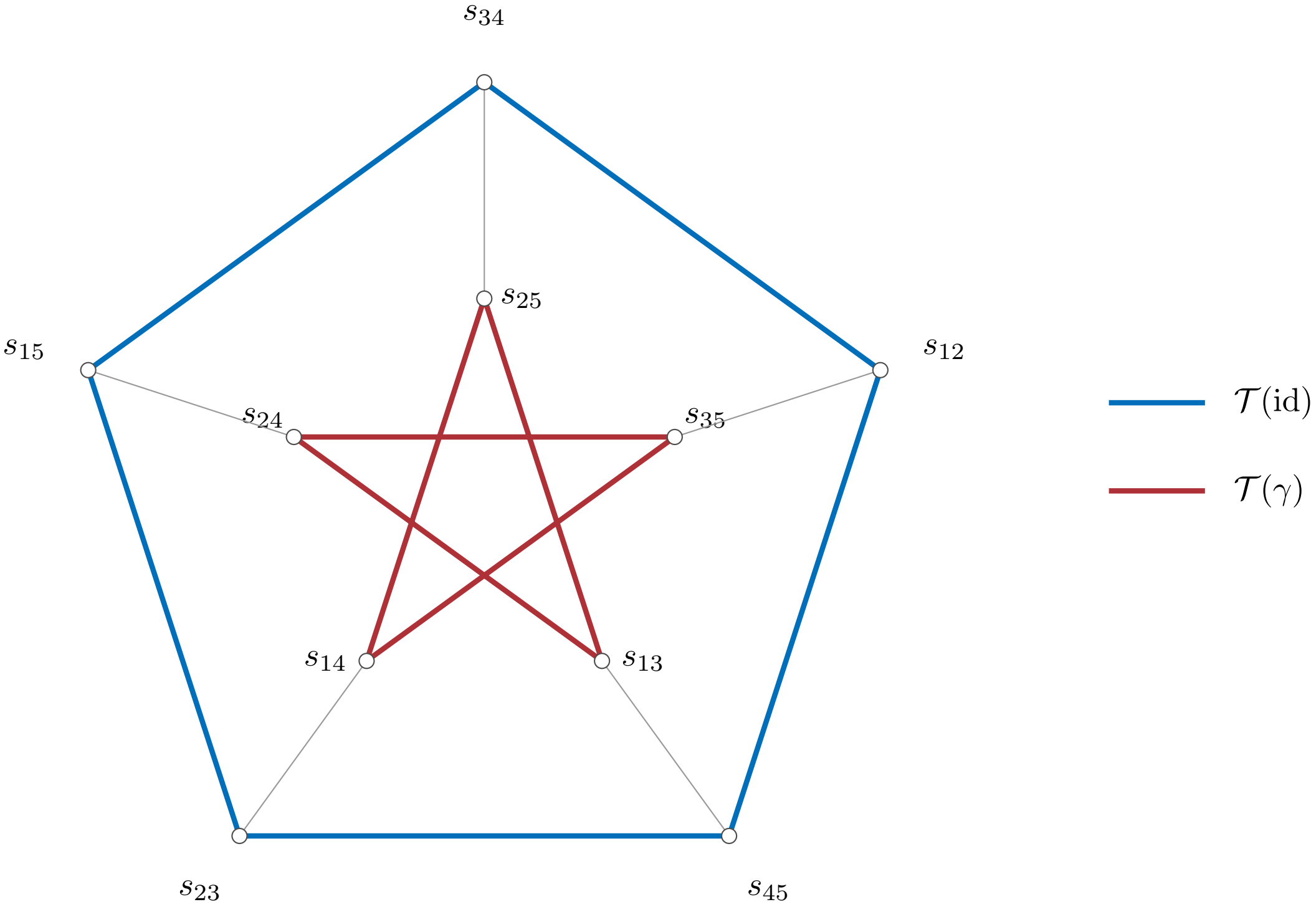
\begin{figure}[t]
\centering
\begin{tikzpicture}[scale=1.7,
    vtx/.style={circle, fill=white, draw=black!70, inner sep=1.6pt},
    lab/.style={font=\small}]
  \def\Ro{2.6}\def\Ri{1.25}
  % outer vertices (poles planar for the identity), clockwise from the top
  \foreach \name/\k/\pole in {A/0/34, B/1/12, C/2/45, D/3/23, E/4/15}{
    \coordinate (\name) at (90-72*\k:\Ro);
    \node[lab] at (90-72*\k:\Ro+0.42) {$s_{\pole}$};}
  % inner vertices (poles planar for 2 4 1 3 5)
  \foreach \name/\k in {J/0, G/1, I/2, H/3, F/4}{
    \coordinate (\name) at (90-72*\k:\Ri);}
  \node[lab, right=1pt] at (J) {$s_{25}$};
  \node[lab, above right=-1pt] at (G) {$s_{35}$};
  \node[lab, right=2pt] at (I) {$s_{13}$};
  \node[lab, left=2pt] at (H) {$s_{14}$};
  \node[lab, above left=-1pt] at (F) {$s_{24}$};
  % spokes: cubic trees planar for neither ordering
  \draw[black!40, thin] (A)--(J) (B)--(G) (C)--(I) (D)--(H) (E)--(F);
  % T(id): outer pentagon
  \draw[NavyBlue, line width=1.6pt] (A)--(B)--(C)--(D)--(E)--cycle;
  % T(2 4 1 3 5): inner pentagram
  \draw[Maroon, line width=1.6pt] (J)--(H)--(G)--(F)--(I)--cycle;
  \foreach \v in {A,B,C,D,E,F,G,H,I,J} \node[vtx] at (\v) {};
  % legend
  \begin{scope}[shift={(3.9,0.6)}]
    \draw[NavyBlue, line width=1.6pt] (0,0)--(0.6,0);
    \node[right, font=\small] at (0.7,0) {$\cT(\textrm{id})$};
    \draw[Maroon, line width=1.6pt] (0,-0.55)--(0.6,-0.55);
    \node[right, font=\small] at (0.7,-0.55) {$\cT(\gamma)$};
    %\draw[black!40, thin] (0,-1.1)--(0.6,-1.1);
    %\node[right, font=\small] at (0.7,-1.1) {neither};
  \end{scope}
\end{tikzpicture}
\caption{The intersection of ${\rm BHV}_4$ with a unit sphere is the Petersen graph.
Each vertex is a tree with a single internal edge, labelled by its pole $1/s_{ij}$ (for
instance, $s_{34}=s_{125}$), and each edge is an orthant, i.e.\ a cubic tree whose two
poles are the labels of its endpoints; for example, the edge joining $s_{12}$ and
$s_{34}$ is the tree with propagators $1/(s_{12}s_{34})$. The trees planar with respect to
the identity $\textrm{id}=1\,2\,3\,4\,5$ form the outer pentagon $\cT(\textrm{id})$ (blue), and those planar with
respect to the ordering $\gamma=2\,4\,1\,3\,5$, corresponding to a simple permutation, form the inner star $\cT(\gamma)$
(red). Note that they share no orthant, i.e.\ $m(\id,\gamma)=0$, they are at distance $d_{\gamma}=2$ and therefore form a packing.}
\label{fiveNaive}
\end{figure}

Two orderings $\alpha,\beta$ have $d(\alpha,\beta)=0$ if and only if they share a cubic
tree, i.e.\ if $\cT(\alpha)$ and $\cT(\beta)$ share an orthant, or equivalently if
$m(\alpha,\beta)\neq 0$. For $n=5$, the orderings $1\,2\,3\,4\,5$ and $1\,3\,5\,2\,4$ have
disjoint sets of trees. In figure~\ref{fiveNaive} we show what is known as the link at the origin of ${\rm BHV}_{4}$, which is the intersection with the unit sphere, and the two sets $\cT (1\,2\,3\,4\,5)$ and $\cT(1\,3\,5\,2\,4)$. Clearly, the two sets do not intersect. 

\begin{defn}
A set of orderings $\{\alpha_1,\ldots,\alpha_k\}$ is a \emph{packing} if
$d(\alpha_i,\alpha_j)>0$ for all $i\neq j$. The \emph{planar packing problem} asks for
the largest packing of orderings of $n$ points, and its size is the \emph{planar packing
number} $\ppn_n$.
\end{defn}

In physical terms, a packing is a set of orderings such that the corresponding
submatrix of double-partial amplitudes $m(\alpha_i,\alpha_j)$ is diagonal. Since the
diagonal entries $m(\alpha_i,\alpha_i)$ do not vanish and the full
$\frac{(n-1)!}{2}\times\frac{(n-1)!}{2}$ matrix of $m(\alpha,\beta)$, which is known to have rank $(n-3)!$
\cite{Cachazo:2013iea} since 2013, one has the upper bound $\ppn_n\le(n-3)!$. More recently, an upper bound on the diagonal degree\footnote{This is defined as the size of the largest non-singular diagonal submatrix of $m(\alpha,\beta)$, where rows and columns do not necessarily have to be the same. Clearly, the diagonal degree is greater or equal to the planar packing number.} of $m(\alpha,\beta)$ was found in \cite{Cachazo:2026dzw}. Such an upper bound is also an upper bound for the packing number,
\begin{equation}
    \frac{\ppn_n}{(n-3)!} \leq e^{-0.01n+O(1)}. 
\end{equation}

However, in this context one can do much better using an
elementary volume bound: the sets $\cT(\alpha_i)$ of a packing consist of $C_{n-2}$ orthants
each and share no orthant, while ${\rm BHV}_{n-1}$ has $(2n-5)!!$ of them, so
\be\label{volumebound}
\ppn_n\ \le\ \frac{(2n-5)!!}{C_{n-2}}=\frac{(n-1)!}{2^{\,n-2}}\,,
\qquad\text{i.e.}\qquad
\frac{\ppn_n}{(n-3)!}\le \frac{(n-1)(n-2)}{2^{\,n-2}}=e^{-n\log 2+O(\log n)}\,.
\ee
This produces the stronger bound
\begin{equation}
    \frac{\ppn_n}{(n-3)!} \leq e^{-0.69n+O(1)}. 
\end{equation}

The planar packing problem is
equivalent to finding the largest clique in the graph whose vertices are orderings and
whose edges join pairs with $m(\alpha,\beta)=0$; such problems are NP-hard in general.
A direct computer search gives the values in table~\ref{tab:pp}. The values for $n=8,9$
are only lower bounds, as an exhaustive search is too expensive. An explicit planar packing for $n=5$ is shown in figure~\ref{fiveNaive}. 

\begin{table}[h]
\centering
\begin{tabular}{@{}c|cccccc@{}}
\toprule
$n$  & 4 & 5 & 6 & 7 & 8 & 9 \\
\midrule
$\ppn_n$ & 1 & 2 & 3 & 6 & $\geq$ 14 & $\geq$ 35 \\
\bottomrule
\end{tabular}
\caption{Planar packing numbers for small $n$.}
\label{tab:pp}
\end{table}

\subsection{Greedy lower bound}

Knowing the number of orderings at distance zero, a lower bound follows from a greedy
strategy. Given an ordering $\alpha$, let ${\cal N}_0(\alpha)$ be the set of orderings at
distance $0$ from it, including $\alpha$, so that $|{\cal N}_0(\alpha)|=\cN_{n,0}=S_{n-1}$.
Starting from the set $\mathcal{P}$ of all orderings and an empty packing $\mathcal{Q}$,
repeatedly select some $\alpha\in\mathcal{P}$, add it to $\mathcal{Q}$, and remove
${\cal N}_0(\alpha)$ from $\mathcal{P}$. Each step removes at most $S_{n-1}$ orderings, so the
algorithm runs for at least
\be
r_n = \left\lceil \frac{(n-1)!}{2\, S_{n-1}}  \right\rceil
\ee
steps, and $\mathcal{Q}$ is a packing by construction. Hence $\ppn_n\ge r_n$, and using
$S_m\sim(3+2\sqrt2)^m m^{-3/2}$,
\be
\log r_n= n\log n-\big(1+\log(3+2\sqrt{2})\big)\,n+O(\log n)
\simeq n\log n-2.76\,n\,.
\ee
Normalized by $(n-3)!$ and combined with the volume upper bound, we get 
\begin{equation}
    e^{-1.76\, n + O(\log n)}<\frac{\ppn_n}{(n-3)!}\le e^{-0.69n+O(1)}.
\end{equation}

\section{Discussion}\label{sec:discussion}

In this work, we have shown that the substitution decomposition tree of a permutation
organizes the leading behavior of the $Z$-integrals $Z_\id(\gamma)$ as $\alpha'\to 0$. The
dictionary is simple: internal edges of the SDT are propagators, monotone nodes are
biadjoint amplitudes $m(\id,\id)$ with massive legs, and simple nodes are finite
$Z$-integrals, i.e.\ cell-zeta values. The order of the leading pole, $n-3-d_\gamma$, is
controlled by a single statistic, the distance $d_\gamma$, which also equals the transcendental
weight of the leading coefficient and, by theorem~\ref{thm:equivalence}, the minimal number
of edges that must be contracted for a cubic tree planar with respect to $\gamma$ to become
planar with respect to the identity. We end with some comments and open directions.

\paragraph{Towards an effective field theory for the leading order.} The rules taking the SDT to its $Z$-integral are very reminiscent of the Feynman rules of a field theory. A natural proposal is that the corresponding field theory can be constructed using
the Berends--Giele recursion for $Z$-integrals of Mafra and Schlotterer
\cite{Mafra:2016mcc}, as mentioned in section \ref{sec:Z}. In that work, $Z_{A\,n}(B\,n)=s_A\,\phi_{A|B}$, where the double
currents $\phi_{A|B}$ solve the equation of motion of a bi-colored scalar $\Phi$ and satisfy
a recursion of the form\footnote{Here we use the conventions of \cite{Mafra:2016mcc}, in
which $Z_\alpha(\beta)$ carries an additional factor of $(\alpha')^{n-3}$, so that the
leading power in \eqref{leadingpower} is $(\alpha')^{d_\gamma}$. The recursion was derived
from an ansatz through order $\alpha'^4$ and proposed to all orders.}
\be\label{BGrecShort}
s_A\,\phi_{A|B}=\sum_{p\ge 2}\ \sum_{\substack{A=A_1\cdots A_p\\ B=B_1\cdots B_p}}\
\sum_{\tau\in S_p} C_p(\tau)\,\prod_{j=1}^{p}\phi_{A_{\tau(j)}|B_j}\,,
\qquad C_p(\tau)=(\alpha')^{p-2}\big(\kappa_p(\tau)+{\cal O}(\alpha' k^2)\big)\,,
\ee
with $\phi_{i|j}=\delta_{ij}$. The numbers $\kappa_p(\tau)$, of weight $p-2$, are the
coefficients of the terms without derivatives in the equation of motion.

So, it is natural to expect that theory obtained from $Z$-theory by dropping all terms with derivatives
from its equation of motion,
\be\label{truncatedEOMShort}
\tfrac12\Box\Phi=[\Phi_1,\Phi_2]+\alpha'^2\zeta_2\big([\Phi_{12},\Phi_{43}]-[\Phi_{13},\Phi_{42}]\big)
+{\cal O}(\alpha'^3\zeta_3\,\Phi^5)\,,
\ee
in the notation of \cite{Mafra:2016mcc} is the one leading to the SDTs.

\paragraph{Beyond the leading order.} Formula \eqref{leadingSDT} only captures the leading
term. It would be interesting to understand whether the SDT also organizes subleading orders
in $\alpha'$. The factorization \eqref{factorization} holds for the full $Z$-integrals on the
pole as $\mathfrak{s}\to 0$, not only for their leading terms, so the SDT should constrain the
pole structure of the expansion to all orders. It is natural to ask how this structure is
reflected in the Berends--Giele recursion for the $\alpha'$-expansion \eqref{BGrecShort}. Note, however, that subleading orders also receive
contributions from the regular part of the integral in \eqref{uintegral}, which is not
captured by the tree, so a new ingredient is needed.

\paragraph{Simple permutations and cell-zeta values.} Simple nodes are the atoms of the
construction: they are the only source of transcendentality in \eqref{leadingSDT}. The data of table~\ref{tab:finite} raise several questions. All classes at $n=8$
give integer combinations of $\zeta_5$ and $\zeta_2\zeta_3$; it would be interesting to know
whether integrality in a suitable basis persists at higher $n$
\cite{Brown:2009qja,brown2014zetavalues}. It would also be interesting to
identify combinatorial features of a simple permutation that determine properties of the
corresponding number, such as whether it is a product of lower-weight zeta values.

\paragraph{The distance as a permutation statistic.} We have proposed $d_\gamma$ as a new
statistic on orderings. We stress that, despite its name, $d(\alpha,\beta)$ is not a metric:
it vanishes whenever two orderings share even a single cubic tree, and it does not satisfy the triangle
inequality. For example, for $n=5$ the orderings $1\,2\,3\,4\,5$ and $1\,3\,5\,2\,4$ are at
distance $2$, while both are at distance $0$ from $1\,2\,5\,4\,3$, which shares the tree
with poles $\{1/s_{12},1/s_{34}\}$ with the former and the tree with poles $\{1/s_{13},1/s_{25}\}$
with the latter. It would be interesting to find a refinement of $d$ that is a genuine
metric, for instance one sensitive to the number of shared trees or to the geometry of
${\rm BHV}_{n-1}$.

\paragraph{Generalizations.} Finally, the biadjoint amplitudes $m(\alpha,\beta)$ and the
spaces $\cT(\alpha)$ are the $k=2$ members of a family associated with the tropical
Grassmannians ${\rm Trop}\,G(k,n)$ and their positive parts \cite{SSTrop,Alex,SWTrop,Cachazo:2019ngv} . It would be interesting to
find the analog of the SDT, and of the notions of simple and monotone for $k\ge 3$, where
generalized orderings and generalized Feynman diagrams replace orderings and cubic trees \cite{Borges:2019csl,Cachazo:2022pnx}.

\acknowledgments

The authors thank Daniel Longenecker, Rajbir Longia and Kledion Shahini for useful discussions, as well as Oliver Schlotterer for useful comments on a previous version of the manuscript. BGU is supported by an NSERC grant at the University of Waterloo. RY is supported by an NSERC Discovery grant and the Canada Research Chairs program.  Research at Perimeter Institute is supported in part by the Government of Canada through the Department of Innovation, Science and Economic Development Canada and by the Province of Ontario through the Ministry of Colleges and Universities.

We used Claude while preparing this manuscript to edit parts of the text, produce figures, and numerically check several of the counting
results. Everything was verified by the authors, who take full
responsibility for the content.

 \appendix

\section{Code for $\cN_{n,d}$}\label{app:mathematica}

The following Wolfram Language code computes the numbers of simple permutations $s_k$ from
\eqref{AAK}, and the row $\{\cN_{n,0},\ldots,\cN_{n,n-3}\}$ from \eqref{Nnd}.

\begin{lstlisting}
(* number of simple permutations s_1,...,s_kmax, from S(F(x)) = F(1-F)/(1+F) - x *)
simpleNumbers[kmax_] := Module[{x, w, psi, ser},
  psi = InverseSeries[Series[Sum[k! x^k, {k, 1, kmax}], {x, 0, kmax}], w];
  ser = Series[w (1 - w)/(1 + w), {w, 0, kmax}] - psi;
  Table[SeriesCoefficient[ser, k], {k, 1, kmax}]];

(* {N[n,0], ..., N[n,n-3]}: orderings of n points at distance d from the identity *)
distanceRow[n_] := Module[{m = n - 1, s, z, u, phi, c},
  s = simpleNumbers[m];
  phi = (1 + z)/(1 - z - (1 + z) Sum[s[[k]] u^(k - 2) z^(k - 1), {k, 4, m}]);
  c = Expand[SeriesCoefficient[phi^m, {z, 0, m - 1}]];
  Table[Coefficient[c, u, d], {d, 0, n - 3}]/(2 m)];

distanceRow[8]   (* {903, 0, 688, 384, 376, 169} *)
\end{lstlisting}

The explicit formula \eqref{Nexplicit} is, however, considerably faster, since it only involves a sum
over partitions of $d$ into parts $\geq 2$. The following is the code implementing it:

\begin{lstlisting}
    (* H(p,q) = [z^q] ((1+z)/(1-z))^p *)
hH[p_, q_] := Sum[Binomial[p, l] Binomial[p + q - l - 1, q - l], {l, 0, q}];

(* partitions of d into parts >= 2 *)
partsGeq2[d_] := Which[d == 0, {{}}, d == 1, {}, True, IntegerPartitions[d, All, Range[2, d]]];

(* {N[n,0], ..., N[n,n-3]} from the explicit formula; t refines by monotone nodes (t = 1 gives N[n,d]) *)
distanceRowExplicit[n_, t_: 1] := Module[{m = n - 1, s},
  s = simpleNumbers[m];
  Table[
   Total[Function[lam,
       Module[{r = Length[lam], q = m - 1 - d - Length[lam], a = Tally[lam]},
        If[q < 0, 0,
         t^q Pochhammer[m, r]/(2 m Times @@ (Factorial /@ a[[All, 2]])) *
          (Times @@ (s[[#[[1]] + 2]]^#[[2]] & /@ a)) hH[m + r, q]]]] /@ partsGeq2[d]],
   {d, 0, n - 3}]];

distanceRowExplicit[8]   (* {903, 0, 688, 384, 376, 169} *)
\end{lstlisting}

%\bibliographystyle{JHEP}
%\bibliography{references}

%=============================================================================
% References. Entries below should be checked against / replaced by INSPIRE BibTeX.

\end{document}